\documentclass[aps,prl,superscriptaddress,reprint,amsmath,amssymb,nofootinbib,nobibnotes]{revtex4-2}
\usepackage{microtype,mathtools,mathrsfs}
\usepackage{iftex,xcolor}
\usepackage[colorlinks=true,linkcolor=blue,citecolor=blue,urlcolor=blue]{hyperref}
\hypersetup{pdftitle={Separation of Gravitational Perturbations of Myers\textendash{}Perry\textendash{}(A)dS Black Holes in Arbitrary Dimensions via a Single Scalar Potential},pdfauthor={Hong-Da Lyu and Jun-Kun Zhao}}
\allowdisplaybreaks[2]
\newcommand{\dd}{\mathrm d}
\newcommand{\ii}{\mathrm i}

\begin{document}
\title{Separation of Gravitational Perturbations of Myers--Perry--(A)dS Black Holes in Arbitrary Dimensions via a Single Scalar Potential}

\author{\textbf{Hong-Da Lyu}}
\email{hongdalyu@buaa.edu.cn}
\affiliation{Key Laboratory of Particle Physics and Particle Irradiation (MOE), Institute of Frontier and\\ Interdisciplinary Science, Shandong University, Qingdao, Shandong 266237, China}
\author{\textbf{Jun-Kun Zhao}}
\email{junkunzhao@itp.ac.cn}
\affiliation{Institute of Theoretical Physics, Chinese Academy of Sciences, Beijing 100190, China}

\begin{abstract}
We separate the gravitational perturbation equations for MP--(A)dS black holes in arbitrary dimensions using a single scalar potential. A covariant second-order differential operator built from the principal tensor of the background reconstructs the metric perturbation from this potential. On each regular branch, the radial and angular factors satisfy independent second-order ordinary differential equations. For generic parameters, the two polarization conditions yield $D(D-3)/2$ distinct branches, matching the number of physical graviton polarizations in $D$ dimensions. For generic asymptotically flat MP black holes, we show that the separation polynomial encodes the joint eigenvalues of the commuting angular operators previously constructed from the Killing--Yano symmetries. Our analysis of the linearized Weyl tensor further confirms that our ansatz generates physical gravitational perturbations for arbitrary rotation parameters, including coincident and vanishing spins. Our results reveal how the principal tensor and the hidden symmetries it generates govern the separability of gravitational perturbations, providing a unified framework for studying the dynamics and stability of rotating black holes in arbitrary dimensions.
\end{abstract}
\maketitle

\emph{Introduction.---}Gravitational waves in $D$ spacetime dimensions carry $D(D-3)/2$ independent polarizations. For rotating black holes, the equations governing these polarizations generally couple the radial and angular dependence of the perturbations. In four dimensions, the separability of the Teukolsky equation~\cite{Teukolsky:1973ha} has made it possible to study both the stability and the characteristic oscillations of Kerr black holes. This separability is closely related to the hidden symmetries of the Kerr geometry~\cite{Houri:2019lnu,Frolov:2017kze}. Despite the success in the Kerr case, it remained unclear for decades how to separate the perturbation equations for two important generalizations of the Kerr solution, namely, the electrically charged Kerr--Newman (KN) black holes~\cite{Newman:1965my} and the higher-dimensional Myers--Perry (MP) black holes~\cite{Myers:1986un,Myers:2011yc}. A key difficulty lies in the coupling between gravitational and electromagnetic perturbations in the KN case and between different gravitational polarizations in the MP case~\cite{Chandrasekhar:1985kt,Durkee:2010qu}.

Recently, Hintz~\cite{Hintz:2026jiw} separated the coupled perturbation equations for KN black holes using a matrix integrating factor (see also~\cite{Yoshida:2026yly,Zhao:2026gen,Gray:2026rzu,Furugori:2026pjx} for generalizations). This result shows that, despite the coupling emphasized by Chandrasekhar~\cite{Chandrasekhar:1985kt}, the perturbation equations retain an underlying separable structure. By constructing commuting angular operators, Santos~\cite{Santos:2026pbu} separated a class of gravitational perturbations of singly spinning MP black holes in arbitrary dimensions (see also~\cite{Kunduri:2006qa,Oota:2008uj,Lunin:2025yth} for earlier studies). Dias and Santos~\cite{Dias:2026zri} subsequently applied a similar approach to massive spin-two fields on Kerr. The full separation of gravitational perturbations of five-dimensional MP black holes with two independent spins was achieved in~\cite{Zhao:2026kcs}. The Killing--Yano (KY) three-form and its associated Killing tensor underlie the hidden symmetries responsible for this separation and also explain the geometric origin of Santos's operators. In arbitrary dimensions, the commuting angular operators generated by KY symmetries provide a natural framework for the complete separation of gravitational perturbations on MP backgrounds~\cite{Zhao:2026kcs}. Similar methods have been applied to charged rotating black holes in supergravity~\cite{Zhou:2026cqs,Santos:2026tzh}. As $D$ increases, however, the effort required to achieve complete separation using these commuting operators grows rapidly, making it difficult to cast the separated equations in a simple and compact form.

Since the entire tower of KY tensors underlying these angular operators is generated by a single principal tensor~\cite{Krtous:2006qy,Frolov:2017kze,Zhao:2026kcs}, it is natural to construct a separation ansatz for gravitational perturbations directly from this tensor, as in the separation of Maxwell and Proca fields~\cite{Lunin:2017drx,Frolov:2018ezx} (see also~\cite{Gray:2026kuk} for related work in four dimensions). In this Letter, we use a single scalar potential to separate the gravitational perturbation equations for MP, MP--AdS, and MP--dS black holes~\cite{Gibbons:2004js,Gibbons:2004uw} (collectively denoted by MP--(A)dS) in arbitrary dimensions $D\geq5$. The scalar potential satisfies independent second-order radial and angular equations, while two algebraic conditions determine $D(D-3)/2$ distinct polarization branches for generic parameters, precisely matching the number of physical graviton polarizations. Our construction accommodates arbitrary rotation parameters and recovers the separated equations of~\cite{Santos:2026pbu,Zhao:2026kcs} in the corresponding limits.

\emph{Background and perturbation equations.---}
We consider MP--(A)dS black holes in $D=2n+\delta\geq5$ dimensions, with $\delta=0,1$, mass parameter $\mu>0$, and $p=n-1+\delta$ rotation parameters $a_i$. We adopt the mostly plus signature and write $R_{ab}=\rho g_{ab}$, where $\rho=2\Lambda/(D-2)=-(D-1)\gamma$. The MP, MP--AdS, and MP--dS solutions correspond to $\gamma=0$, $L^{-2}$, and $-L^{-2}$, respectively, with $L$ the curvature radius for $\gamma\neq0$. We assume $\Xi_i=1-\gamma a_i^2>0$ and work in the exterior region $r_+<r<\infty$ for $\gamma\geq0$ and $r_+<r<r_{\rm c}$ for $\gamma<0$, where $r_+>0$ and $r_{\rm c}$ denote the event and cosmological horizon radii, respectively.

For a metric perturbation $h_{ab}$, the linearized Einstein equations read $\delta R_{ab}[h]=\rho h_{ab}$. In the transverse traceless gauge, $\nabla^ah_{ab}=0$ and $h^a{}_a=0$, they reduce to
\begin{equation}\label{eq:einstein}
 (\mathcal P h)_{ab}\equiv\Box h_{ab}+2R_{acbd}h^{cd}=0 \,,
\end{equation}
where $\Box\equiv\nabla^a\nabla_a$. Our separation relies on the hidden symmetries of the black hole background. For generic rotation parameters, these symmetries are generated by a nondegenerate closed conformal Killing--Yano (CCKY) two-form $\mathcal H_{ab}$, known as the principal tensor~\cite{Chen:2006xh,Kubiznak:2006kt,Frolov:2017kze}. When rotation parameters coincide in magnitude or vanish, we take its smooth limit. Its divergence defines the primary Killing vector, $\xi_a=\nabla^b\mathcal H_{ba}/(D-1)$, which in Boyer--Lindquist coordinates adapted to the static frame at $\mu=0$ takes the form $\xi=\partial_t+\gamma\sum_{i=1}^{p}a_i\partial_{\phi_i}$. With $J=\ii\mathcal H$ and $\zeta_a=\ii\xi_a$, the CCKY equation reads $\nabla_a J_{bc}=g_{ab}\zeta_c-g_{ac}\zeta_b$. Throughout, we use the background metric for index contractions in matrix products.

\emph{Gravitational perturbations from a scalar potential.---}
We reconstruct the metric perturbation $h_{ab}$ from a single scalar potential $Z$ using a covariant second-order differential operator. For constant polarization parameters $s$ and $\sigma$ satisfying $s\sigma(s^2-\sigma^2)\neq0$, we set $\alpha=s+\sigma$, $\beta=s\sigma$, and $\tau=(s-\sigma)^{-1}$. Defining the polarization tensor $B_z=(zI+J)^{-1}$ wherever the inverse exists, we construct two one-forms from $Z$,
\begin{equation}\label{eq:oneforms}
 A_s=B_s(\dd Z-2\tau\zeta Z) \,,\qquad A_\sigma=B_\sigma(\dd Z+2\tau\zeta Z) \,.
\end{equation}
Setting $U=A_s+A_\sigma$ and $w=\zeta\cdot(A_s-A_\sigma)/\alpha$, we obtain the metric perturbation
\begin{equation}\label{eq:h}
 h_{ab}=(B_s)_{(a}{}^c\nabla_{|c|}(A_\sigma)_{b)} -\tau(B_s\zeta)_{(a}U_{b)}-w(B_s)_{(ab)}\,.
\end{equation}
The metric perturbation is invariant under $s\leftrightarrow\sigma$ for arbitrary $Z$.

A sufficient condition for~\eqref{eq:h} to yield a transverse traceless solution of~\eqref{eq:einstein} is that $Z$ satisfy the following three scalar equations, with $f=\zeta\cdot U$:
\begin{subequations}\label{eq:conditions}
\begin{align}
 (\Box+2\rho)Z&=2f\,, \label{eq:wave}\\
 \nabla\cdot A_s=-\nabla\cdot A_\sigma &=\tau(f-2\rho Z)-w\,. \label{eq:divergence}
\end{align}
\end{subequations}

For arbitrary $Z$, differentiating~\eqref{eq:oneforms} and using the CCKY equation yields the identity
\begin{equation}\label{eq:twist}
 \big[(\alpha+\mathrm{ad}_J)h\big]_{ab}
 =\nabla_{(a}U_{b)}\,,
\end{equation}
where $(\mathrm{ad}_J h)_{ab}\equiv(Jh-hJ)_{ab}=2J_{(a}{}^ch_{b)c}$. The divergence equations~\eqref{eq:divergence} imply $\nabla_a U^a=0$, so taking the trace of~\eqref{eq:twist} gives $h^a{}_a=0$. Taking the divergence of~\eqref{eq:h} further yields $\nabla^ah_{ab}=0$.

Under the same conditions, the metric perturbation $h[Z]$ defined by~\eqref{eq:h} satisfies the identity
\begin{equation}\label{eq:intertwining}
 \mathcal P h[Z]=h\big[(\Box+2\rho)Z-2f\big]
\end{equation}
wherever the reconstruction is regular (see Sec.~I of the Supplemental Material (SM)~\cite{supp}). Equation~\eqref{eq:wave} then gives $\mathcal P h=0$. Thus, the scalar wave equation~\eqref{eq:wave} encodes the gravitational dynamics, while the divergence equations~\eqref{eq:divergence} enforce the transverse traceless gauge.

\emph{Radial and angular equations.---}
We now separate the scalar wave equation~\eqref{eq:wave} into one radial and $n-1$ angular equations, all of second order, and reduce the divergence conditions~\eqref{eq:divergence} to two algebraic constraints on the polarization parameters. We first assume that the rotation parameters $a_1,\ldots,a_p$ are nonzero and pairwise distinct in magnitude. As in~\cite{Zhao:2026kcs}, we define the separation coordinates $x_u$ ($u=1,\ldots,n$) through the eigenvalue pairs $\pm x_u$ of $J^a{}_b$, which has an additional zero eigenvalue in odd dimensions. We set $x_n=-\ii r$ and use $x_1,\ldots,x_{n-1}$ as latitude coordinates. Writing $y_u=x_u^2$, we have $y_n=-r^2$, while $y_1,\ldots,y_{n-1}$ are the roots of $\sum_{i=1}^n b_i/(y-a_i^2)=0$, where $b_i$ are the squared direction cosines satisfying
$\sum_{i=1}^n b_i=1$. In even dimensions, we set $a_n=0$ for the unpaired spatial direction. The rotation parameters thus fix the ranges of the latitude coordinates, with each $y_u$ varying between a distinct pair of adjacent values of $a_i^2$. We seek solutions of the form
\begin{equation}\label{eq:Z}
 Z=e^{-\ii\omega t+\ii\sum_{i=1}^p m_i\phi_i} \prod_{u=1}^{n}\Psi_u(x_u)\,,
\end{equation}
where $\omega\in\mathbb C$ and $m_i\in\mathbb Z$.

For each $x=x_u$, we introduce the functions
\begin{equation}\label{eq:X}
\begin{split}
 T(x)&=\prod_{i=1}^{p}(x^2-a_i^2)\,,\quad X_0(x)=(1-\gamma x^2)T(x)\,,\\
 X_u(x)&=X_0(x)-\delta_{un}(-1)^p\mu(\ii x)^{1+\delta}\,,\\
 K(x)&=T(x)\left[\omega+(1-\gamma x^2) \sum_{i=1}^{p}\frac{a_i m_i}{x^2-a_i^2}\right]\,.
\end{split}
\end{equation}
Only the radial function $X_n$ depends on the mass parameter $\mu$. At a horizon $r_h$ ($r_+$ or $r_{\rm c}$), $X_n(-\ii r_h)=0$ and $K(-\ii r_h)/T(-\ii r_h)=\omega-\sum_i m_i\Omega_i(r_h)$, where $\Omega_i(r_h)=a_i(1+\gamma r_h^2)/(r_h^2+a_i^2)$. On each principal two-plane associated with the eigenvalues $\pm x$, we have $J^2=x^2I$ and hence $B_z=(zI-J)/(z^2-x^2)$. The denominators of the polarization tensors $B_s$ and $B_\sigma$ thus combine to give $\chi(x)=(x^2-s^2)(x^2-\sigma^2)=v(x)v(-x)$, where $v(x)=(x-s)(x-\sigma)=x^2-\alpha x+\beta$. We define the potential
\begin{equation}\label{eq:potential}
 V(x)=\frac{K^2}{X_u} -\frac{4(x^2+\beta)X_u-2\alpha(x^2-\beta)K}{\chi}\,.
\end{equation}

The key to separation is that the product ansatz~\eqref{eq:Z} reduces the scalar wave equation~\eqref{eq:wave} to a weighted sum of single-variable terms (Sec.~I of the SM),
\begin{equation}\label{eq:interpolate}
 \sum_{u=1}^n\frac{q_u}{W'(y_u)}=0\,, \qquad W(y)=\prod_{u=1}^n(y-y_u)\,.
\end{equation}
Here, for $x=x_u$ and $y=x^2$, we have $y^\delta q_u=2\rho y^p+V(x)-\delta V(0)-\frac{x^\delta\chi}{\Psi_u}\big(\frac{X_u\Psi_u'}{x^\delta\chi}\big)'$ wherever $Z\neq0$, with primes denoting derivatives with respect to the argument. The sum in~\eqref{eq:interpolate} is precisely the coefficient of $y^{n-1}$ in the Lagrange polynomial $Q(y)=\sum_{u=1}^n q_u\frac{W(y)}{(y-y_u)W'(y_u)}$ interpolating the points $(y_u,q_u)$. Hence $\deg Q\leq n-2$. Since each $q_u$ depends only on
$x_u$, varying any one coordinate leaves the other $n-1$ points fixed. These points uniquely determine $Q$, whose coefficients are therefore constants.

The $n-1$ coefficients of $Q$ thus provide the separation constants $\lambda_j$. We write
\begin{equation}\label{eq:L}
\begin{split}
 Q(y)&=\sum_{j=1}^{n-1}(-1)^{j-1} \lambda_j y^{n-1-j}\,,\\
 P(y)&=-2\rho y^p+y^\delta Q(y)+\delta V(0)\,.
\end{split}
\end{equation}
The last term in the separation polynomial $P(y)$ arises from the additional zero eigenvalue of $J$ in odd dimensions. The interpolation conditions $q_u=Q(y_u)$ then yield the radial and angular equations in the same form,
\begin{equation}\label{eq:master}
 x^\delta\chi\left(\frac{X_u}{x^\delta\chi}\Psi_u'\right)' +\big[P(x^2)-V(x)\big]\Psi_u=0\,.
\end{equation}
These equations hold wherever $X_u\chi\neq0$ and share the same separation constants and polarization parameters.

To impose the divergence conditions~\eqref{eq:divergence}, we use~\eqref{eq:master} to eliminate $\Psi_u''$. All terms proportional to $\Psi_u'$ then cancel identically, leaving the algebraic polarization conditions (see Sec.~I of the SM)
\begin{equation}\label{eq:rem}
 F(s)=F(\sigma)=0\,,
\end{equation}
where $F(x)=\alpha(2x-\alpha)[x(P(x^2)-K')+\delta K]+2\alpha[xX_0'-(1+\delta)X_0]-(\alpha^2+4\beta)K$. Equivalently, setting both coefficients of the remainder of $F(x)$ upon division by $v(x)$ to zero gives two algebraic equations for $\alpha$ and $\beta$.

Thus, the product ansatz~\eqref{eq:Z} reduces the scalar system~\eqref{eq:conditions} to the separated equations~\eqref{eq:master} and the algebraic polarization conditions~\eqref{eq:rem}.

\emph{Coincident and zero spins.---}The separation extends to arbitrary rotation parameters, including multiple groups of coincident spins and any number of vanishing spins, provided that the polarization tensors remain regular. We treat each group separately. When several $a_i^2$ approach a common value $C$, the corresponding latitude intervals shrink to points. On the associated principal planes, $B_s$ and $B_\sigma$ have regular limits if and only if $\chi(\sqrt C)\neq0$. To retain the angular degrees of freedom, we set $a_i^2=C+\kappa d_i$ and introduce the rescaled latitude $t_*=(y-C)/\kappa$, with distinct $d_i$ within each group. Each shrinking interval then has a finite, nonzero length in $t_*$ as $\kappa\to0$. In even dimensions, the unpaired direction is included in the group at $C=0$ with $a_n=d_n=0$.

Under this rescaling, the differential terms in~\eqref{eq:master} acquire a common factor $\kappa^e$, where $e=M-2$ for $C>0$ and $e=M-1$ for $C=0$, with $M$ the number of rotation planes in the group. We allow the separation constants to vary with $\kappa$ and denote the resulting polynomial by $P_\kappa$. We assume that $P_\kappa(y)$ has a finite limit $P(y)$ at fixed $y$. Dividing~\eqref{eq:master} by $\kappa^e$ yields a regular second-order equation on each open rescaled interval, provided that $\kappa^{-e}P_\kappa(C+\kappa t_*)$ has a finite limit. Expanding $P_\kappa(y)$ about $y=C$, we find that $P(y)$ must be divisible by $(y-C)^e$. The rescaled limit $\widehat P_C(t_*)$ is a polynomial of degree at most $e$, with the coefficient of $t_*^e$ given by $P^{(e)}(C)/e!$. The coefficients of $t_*^j$ with $0\leq j<e$ in $\widehat P_C(t_*)$ compensate for the $e$ constraints on $P$, preserving all $n-1$ independent separation constants. In odd dimensions the prescribed constant term is counted only once. For modes smooth at the axes, $P^{(e)}(C)$ depends on the azimuthal numbers and the harmonic degree of the group but is independent of the choice of $d_i$. The polarization conditions~\eqref{eq:rem} retain the form $v(x)\mid F(x)$ with the limiting polynomial $P$ (Sec.~II of the SM).

\emph{Polarization branches and curvature perturbations.---}For nonzero spins of pairwise distinct magnitudes, the unordered regular pairs $\{s,\sigma\}$ satisfying the polarization conditions~\eqref{eq:rem} are in one-to-one correspondence with the common zeros of the two polynomial equations in $\alpha$ and $\beta$ subject to $\alpha\beta(\alpha^2-4\beta)\neq0$. For arbitrary integer azimuthal numbers $m_i$ and generic values of the rotation parameters, frequency, and separation constants, there are exactly $D(D-3)/2$ such pairs (Sec.~III of the SM). This count, obtained before imposing regularity at the axes or radial boundary conditions, precisely matches the number of physical polarizations of a massless graviton in $D$ dimensions.

To show that the metric perturbations reconstructed from $Z$ are physical, we consider a gauge-invariant component of the linearized Weyl tensor~\cite{Durkee:2010qu}. For nonzero rotation parameters of pairwise distinct magnitudes, let $N_x$ and $N_z$ be null eigenvectors of $J$ with eigenvalues $x$ and $z$ in the radial and latitude planes, respectively, normalized by $\zeta_a N_x^a=\zeta_a N_z^a=1$. For each principal coordinate $x=x_u$, define $D_x=\partial_x+K/X_u$ and $\mathcal T_x=(vD_x^2-v'D_x+2)/v^2$. The corresponding Weyl component of the metric perturbation~\eqref{eq:h} factorizes as (Sec.~IV of the SM)
\begin{equation}\label{eq:null}
 \delta C(N_x,N_z,N_x,N_z) =-\frac{(x-z)^2}{2}\mathcal T_x\mathcal T_z Z\,.
\end{equation}
On each regular polarization branch, choosing two independent local solutions of~\eqref{eq:master} for each coordinate gives $2^n$ product solutions. Since this Weyl component vanishes for any pure gauge perturbation, it suffices to establish the linear independence of the $2^n$ functions $\mathcal T_x\mathcal T_z Z$ to prove that the reconstructed metric perturbations are linearly independent modulo gauge. The factorization~\eqref{eq:null} thus reduces the problem to establishing the injectivity of $\mathcal T_x$ and $\mathcal T_z$ on their respective solution spaces.

Consider a solution $\Psi$ of~\eqref{eq:master} satisfying $\mathcal T_x\Psi=0$. Setting $I'=K/X_u$ and $\widetilde\Psi=e^I\Psi$, we obtain $v\widetilde\Psi''-v'\widetilde\Psi'+2\widetilde\Psi=0$. Differentiating gives $v\widetilde\Psi'''=0$, so that
\begin{equation}
 \widetilde\Psi=c_2(x^2-\beta)+c_1(x-\alpha/2) \,.
\end{equation}
Substituting $\Psi=e^{-I}\widetilde\Psi$ into~\eqref{eq:master} and comparing powers of $x$ shows that a nontrivial kernel requires $\mathcal B=0$, where $\mathcal B$ is defined in~(S27) of the SM. Thus, whenever $\mathcal B\neq0$, both $\mathcal T_x$ and $\mathcal T_z$ are injective, and the $2^n$ reconstructed metric perturbations are linearly independent modulo gauge. For asymptotically flat black holes, this holds at all nonzero frequencies. For $\gamma\ne0$, the same comparison fixes $c_1$ in terms of $c_2$, so each kernel has dimension at most one even when $\mathcal B=0$. In this case, choosing solutions outside the respective kernels still yields a nonzero Weyl component, implying that the corresponding metric perturbation is not pure gauge.

Finally, for arbitrary rotation parameters, including coincident and vanishing spins, any integer azimuthal numbers $m_i$, and any $\omega\in\mathbb C\setminus\{0\}$, one can choose the separation constants and a regular polarization pair $\{s,\sigma\}$ such that the $2^n$ local product solutions yield metric perturbations that are linearly independent modulo gauge (Sec.~IV of the SM).

\emph{Relation to angular symmetry operators.---}Consider a nonextremal, asymptotically flat MP black hole with nonzero spins of pairwise distinct magnitudes. We normalize the commuting angular operators of~\cite{Zhao:2026kcs} as in Sec.~V of the SM. For fixed Fourier labels, the separation polynomial $P$ determines their joint eigenvalues. In the principal frame, the extreme Weyl components $\Omega=(\Omega_{ij})$ of~\eqref{eq:h} satisfy
\begin{equation}\label{eq:fj}
 \begin{aligned}
 J_j\Omega&=\lambda_j\Omega,\qquad j=1,\ldots,n-1,\\
 F\Omega&=\nu\Omega,\qquad \beta\nu=\alpha k_w-2a_\Pi.
 \end{aligned}
\end{equation}
Here the eigenvalues $\lambda_j$ coincide with the separation constants in~\eqref{eq:L}. The second line applies only in odd dimensions, where the KY three-form generates the first-order angular operator $F$. Its eigenvalue $\nu$ is likewise encoded in the separation polynomial through its constant term, $P(0)=V(0)=(-1)^n(k_w^2+2a_\Pi\nu)$, where $a_\Pi=\prod_i a_i$ and $k_w=\sum_i m_i\prod_{l\ne i}a_l-\omega a_\Pi$ (Sec.~V of the SM).

In $D=5$ and for $\omega\ne0$, all five independent Weyl components share a single radial amplitude, $\Omega_{ij}=R(r)A_{ij}(x_1)$, with the Fourier phase suppressed. Eliminating $\alpha$ and $\beta$ using~\eqref{eq:rem} and~\eqref{eq:fj} reproduces the quintic spectral relation of~\cite{Zhao:2026kcs}, which in our conventions reads $H(\lambda_1,\nu)=0$. The scalar and curvature equations are locally equivalent on each regular branch (Sec.~V of the SM). At fixed $(\omega,m_i,\lambda_1)$, $\nu$ uniquely labels the branches, so the corresponding perturbations are linearly independent modulo gauge. For five-dimensional MP--AdS black holes, the polarization conditions reproduce the spectral relation for neutral gravitational perturbations derived in~\cite{Zhou:2026cqs} (Sec.~V of the SM).

In the singly spinning limit with $a_1=a>0$, we restrict to perturbations invariant under rotations of the transverse $S^{D-4}$. In $D=5$, we also impose reflection symmetry on $S^1$. For $\omega\ne0$, we recover the angular and radial equations of Santos~\cite{Santos:2026pbu} (Sec.~V of the SM). The three angular amplitudes form a joint eigenfunction of $K_C$ and $K_3$ with respective eigenvalues
\begin{equation}\label{eq:santos}
 \begin{aligned}
 \lambda_{\rm S}&=\lambda_1+(a\omega-m_1)^2+2(D-2) \,,\\
 \nu_{\rm S}&=(D-1)\omega\alpha-\lambda_1-2(D-3) \,.
 \end{aligned}
\end{equation}
The polarization conditions~\eqref{eq:rem} imply Santos's cubic spectral relation. In $D=5$, the regular reconstruction selects the branch $\nu_{\rm S}=\lambda_1/3$ (Sec.~V of the SM).

\emph{Discussion.---}We have shown that gravitational perturbations of MP--(A)dS black holes in arbitrary dimensions admit a separation in terms of a single scalar potential. By exploiting the principal tensor directly in the metric ansatz~\eqref{eq:h}, we obtain the separated equations~\eqref{eq:master} without first constructing the commuting angular operators of~\cite{Santos:2026pbu,Zhao:2026kcs}. Remarkably, the divergence constraints~\eqref{eq:divergence} reduce to just two algebraic conditions~\eqref{eq:rem}, which determine the polarization branches in arbitrary spacetime dimensions. The factorized, gauge-invariant Weyl component~\eqref{eq:null} and its limiting forms show that our ansatz generates physical perturbations for arbitrary rotation parameters.

When two or more spins coincide, however, our ansatz may miss certain physical gravitational perturbations. Since the regular reconstruction~\eqref{eq:h} preserves the enhanced rotational symmetry, it can only generate modes belonging to representations that occur among smooth scalar harmonics (Sec.~IV of the SM). This excludes certain physical tensor modes (see, e.g.,~\cite{Murata:2008yx,Murata:2008xr}). Whether these modes can be recovered through a singular limit of the polarization parameters as the spins approach equality remains open.

A natural extension is to generalized Kerr--NUT--(A)dS spacetimes~\cite{Houri:2008th,Houri:2008ng}. An open question is how to supplement the scalar ansatz with vector and tensor harmonics on the base spaces associated with constant eigenvalues of the CCKY two-form (see~\cite{Oota:2008uj} for tensor perturbations). On MP--(A)dS backgrounds, our ansatz also yields solutions of the massive Fierz--Pauli equation. By~\eqref{eq:intertwining}, it suffices to replace $\Box$ by $\Box-m^2$ in~\eqref{eq:wave} while keeping~\eqref{eq:divergence} unchanged. This amounts to the shift $P(y)\to P(y)+m^2y^p$ in~\eqref{eq:master} and~\eqref{eq:rem}. Together with earlier results for the Dirac equation~\cite{Oota:2007vx,Cariglia:2011qb} and for vector fields~\cite{Lunin:2017drx,Frolov:2018ezx}, our findings raise the question of whether the principal tensor provides a unified framework for separating fields of arbitrary spin on rotating black hole backgrounds.

For MP--(A)dS black holes, an important next step is to translate the physical boundary conditions on $h_{ab}$ into conditions on $Z$, particularly in asymptotically AdS spacetimes. This would allow us to study quasinormal modes and determine how the independent spins and the cosmological constant affect the onset of ultraspinning~\cite{Dias:2010gk,Dias:2011jg} and superradiant~\cite{Kunduri:2006qa,Cardoso:2013pza} instabilities.

\par\medskip
\emph{Note added.---}After completing this work, we became aware of~\cite{Gray:2026kuk}, which announces a forthcoming paper on the separation of spin-two fields in higher-dimensional Kerr--NUT--(A)dS spacetimes. Our results were obtained independently. The paper was not publicly available at the time of our submission, precluding a detailed comparison.

\par\medskip
\emph{Acknowledgments.---}We thank Li Li, Peng-Cheng Li, Ningqiang Song and Tieguang Zi for helpful discussions. This work was supported in part by the National Natural Science Foundation of China (Grant Nos.~12505087 and 12447134). H.-D.~L. was also supported by the Postdoctoral Innovation Project of Shandong Province (Grant No.~SDCX-ZG-202503036).

\bibliography{refs}
\end{document}


\renewcommand{\citenumfont}[1]{S#1}
\renewcommand{\bibnumfmt}[1]{[S#1]}
\renewcommand{\bibsection}{%
  \begingroup
  \renewcommand{\addcontentsline}[3]{}
  \section*{References}%
  \endgroup
}

\title{Supplemental Material for\texorpdfstring{\\}{ }\textit{Separation of Gravitational Perturbations of Myers--Perry--(A)dS Black Holes\texorpdfstring{\\}{ }in Arbitrary Dimensions via a Single Scalar Potential}}

\author{\textbf{Hong-Da Lyu}}
\affiliation{Key Laboratory of Particle Physics and Particle Irradiation (MOE), Institute of Frontier and\\ Interdisciplinary Science, Shandong University, Qingdao, Shandong 266237, China}

\author{\textbf{Jun-Kun Zhao}}
\affiliation{Institute of Theoretical Physics, Chinese Academy of Sciences, Beijing 100190, China}

\maketitle
\setcounter{secnumdepth}{1}
\setcounter{tocdepth}{1}
\tableofcontents
\vspace{1.0\baselineskip}

We follow the notation of the main text and use $[\nabla_a,\nabla_b]v_c=R_{abcd}v^d$. Equation numbers without the prefix S refer to the main text.

\section{Separation of the linearized Einstein equations}\label{sm:loc}
\emph{Covariant reconstruction.---}Assume that $B_s,B_\sigma$ are regular and $s\sigma(s^2-\sigma^2)\ne0$. Define the residuals of Eq.~(4) by
\begin{equation}\label{sm:loc-rec}
 \mathcal E\equiv (\Box+2\rho)Z-2f \,,\qquad \mathcal D_s\equiv \nabla\cdot A_s-\tau(f-2\rho Z)+w \,,\qquad \mathcal D_\sigma\equiv \nabla\cdot A_\sigma+\tau(f-2\rho Z)-w \,.
\end{equation}
Let $M_{ab}(s,\sigma)$ denote the right-hand side of Eq.~(3) before symmetrization, so $h_{ab}=M_{(ab)}$. Differentiating Eq.~(2) and using the CCKY equation and $\nabla_{(a}\zeta_{b)}=0$ gives
\begin{equation*}
 (sI+J)\big[M(s,\sigma)-M(\sigma,s)^\top\big](\sigma I-J) =\big[\zeta\cdot(A_s-A_\sigma)-\alpha w\big]g=0 \,.
\end{equation*}
Thus $M(\sigma,s)=M(s,\sigma)^\top$. The symmetric part and trace of $\nabla U=(sI+J)M+(\sigma I+J)M^\top$ give
\begin{equation}\label{sm:loc-ad}
 [(\alpha+\operatorname{ad}_J)h]_{ab}=\nabla_{(a}U_{b)} \,,\qquad \alpha h^a{}_a=\nabla\cdot U=\mathcal D_s+\mathcal D_\sigma \,.
\end{equation}
Taking the divergence of $(sI+J)M$ in its second index and commuting derivatives of $A_\sigma$ gives
\begin{equation*}
 \nabla^a M_{ba}=\tau(\rho U_b-2h_{bc}\zeta^c) +(B_s)_b{}^c\big[\nabla_c\mathcal D_\sigma+(\alpha^{-1}-\tau)\zeta_c\,\nabla\cdot U\big] \,.
\end{equation*}
Adding the counterpart under $s\leftrightarrow\sigma$ and using $\tau(B_\sigma-B_s)=B_sB_\sigma$ yields
\begin{equation}\label{sm:loc-div}
 2\nabla^a h_{ab}=(B_s)_b{}^c\nabla_c\mathcal D_\sigma+(B_\sigma)_b{}^c\nabla_c\mathcal D_s +\frac{2}{\alpha}\big[(\alpha I+J)B_sB_\sigma\zeta\big]_b (\mathcal D_s+\mathcal D_\sigma) \,.
\end{equation}
Equation~(4b) sets $\mathcal D_s=\mathcal D_\sigma=0$, so Eqs.~\eqref{sm:loc-ad} and~\eqref{sm:loc-div} give $h^a{}_a=0$ and $\nabla^a h_{ab}=0$.

To derive Eq.~(6), we first evaluate $\mathcal P h[Z]$ for arbitrary $Z$. The CCKY equation gives $[\Box,J]v=2\dd(\zeta\cdot v)-2\zeta\,\nabla\cdot v$ for any one-form $v$. Applying $\Box+\rho$ to $(sI+J)A_s=\dd Z-2\tau\zeta Z$ and then adding the result with $s$ and $\sigma$ interchanged, we obtain
\begin{equation}\label{sm:wave-U}
  (\Box+\rho)A_s=A_s[\mathcal E]+2M\zeta+2\tau(\nabla\zeta)U+2u_s\mathcal D_s \,,\qquad  (\Box+\rho)U=U[\mathcal E]+4h\zeta+2\sum_{z=s,\sigma}u_z\mathcal D_z \,,
\end{equation}
where we have used $(\Box+\rho)\zeta=0$, $[\nabla\zeta,J]=0$ and $\tau(sI+J)U=A_\sigma+2\tau\dd Z$. Here $u_z=B_z\zeta$ and $(\nabla\zeta)_{ab}=\nabla_a\zeta_b$.

Define $(\mathcal G v)_{ab}=2\nabla_{(a}v_{b)}$ and $(u\odot v)_{ab}=u_{(a}v_{b)}$. The integrability condition for the CCKY tensor implies that the curvature term in $\mathcal P$ commutes with $\operatorname{ad}_J$. The product rule then gives $[\mathcal P,\operatorname{ad}_J]h=2\mathcal G(h\zeta)-4\zeta\odot(\nabla\cdot h)$. Applying $\mathcal P$ to Eq.~\eqref{sm:loc-ad}, we obtain
\begin{equation*}
 (\alpha+\operatorname{ad}_J)\big(\mathcal P h[Z]-h[\mathcal E]\big) =\sum_{z=s,\sigma}\mathcal G(u_z\mathcal D_z)+4\zeta\odot(\nabla\cdot h) \,,
\end{equation*}
where we have used $\mathcal P\mathcal G=\mathcal G(\Box+\rho)$ and Eq.~\eqref{sm:wave-U}. The terms proportional to $\mathcal G(h\zeta)$ cancel.

Substituting Eq.~\eqref{sm:loc-div} and expanding the derivatives on the right-hand side, we can factor out $\alpha+\operatorname{ad}_J$ on both sides. Cancelling this common factor gives
\begin{equation}\label{sm:offshell}
 \mathcal P h[Z]=h[\mathcal E]+\sum_{z=s,\sigma} \left[2u_z\odot B_{\alpha-z}\left(\dd\mathcal D_z+\frac{2z}{\alpha}u_z\mathcal D_z\right) +\frac{\mathcal D_z}{\alpha}\mathcal G u_z\right] \,,
\end{equation}
where we have used $Ju_z=\zeta-zu_z$ and the identities $(\alpha+\operatorname{ad}_J)(u_z\odot B_{\alpha-z}v)=u_z\odot v+\zeta\odot B_{\alpha-z}v$ and $\operatorname{ad}_J(\mathcal G u_z)=4u_z\odot Ju_z$. At each point, $\alpha+\operatorname{ad}_J$ is invertible for generic $\alpha$. Since both sides of Eq.~\eqref{sm:offshell} are rational in $s,\sigma$ at fixed $Z$, the identity holds wherever the reconstruction is regular. Imposing Eq.~(4b) sets $\mathcal D_s=\mathcal D_\sigma=0$, reducing Eq.~\eqref{sm:offshell} to Eq.~(6). Equation~(4a) then yields $\mathcal P h=0$.

\emph{Radial and angular equations.---}We first assume that the rotation parameters are nonzero and pairwise distinct in magnitude. The MP--(A)dS metric~\cite{Gibbons:2004js,Gibbons:2004uw} admits the complex orthonormal frame
\begin{equation}\label{sm:frame}
 e_u=\sqrt{C_uX_u}\,\partial_{x_u} \,,\qquad \sqrt{C_uX_u}\,e_{\hat u}=-C_uT(x_u)\mathsf L(y_u) \,,\qquad e_0=-\sqrt{-\frac{T(0)}{W(0)}}\,\mathsf L(0) \,,
\end{equation}
where $C_u=-1/[y_u^\delta W'(y_u)]$ and $\mathsf L(y)=\partial_t-(1-\gamma y)\sum_{i=1}^p a_i\partial_{\phi_i}/(y-a_i^2)$. Each pair $(e_u,e_{\hat u})$ spans a principal two-plane of $\mathcal H$, with $\mathcal H(e_u,e_{\hat u})=x_u$. The additional vector $e_0$ is present only in odd dimensions. Comparing the coefficients of $1/y$ at infinity in the partial fraction expansion of $T(\sqrt y)\mathsf L(y)/[y^\delta W(y)]$ and using $\mathsf L(\infty)=\xi$, we obtain $\xi=\sum_u\sqrt{C_uX_u}\,e_{\hat u}+\delta\sqrt{-T(0)/W(0)}\,e_0$. The frame determinant gives $\partial_{x_u}\log(\sqrt{|g|}C_u)=-\delta/x_u$.

For the product ansatz~(7), $\mathsf L(x^2)Z=-\ii(K/T)Z$. Using $B_s=(sI-J)/(s^2-x_u^2)$ on each principal plane, we obtain
\begin{equation}\label{sm:plane-terms}
 \begin{split}
 \frac{\Box Z}{Z}&=\sum_u C_u\left[\frac{x^\delta}{\Psi_u}\left(\frac{X_u\Psi_u'}{x^\delta}\right)'-\frac{K^2}{X_u}\right]+\frac{\delta K(0)^2}{T(0)W(0)} \,,\\
 \frac{\zeta\cdot A_s}{Z}&=\sum_u C_u\frac{xX_u\Psi_u'/\Psi_u+s(K-2\tau X_u)}{x^2-s^2}+\frac{\delta[K(0)-2\tau T(0)]}{sW(0)} \,,
 \end{split}
\end{equation}
where $x=x_u$ in both sums.

For arbitrary separation constants $\lambda_j$ in Eq.~(11), define $R_u=y_u^\delta[Q(y_u)-q_u]$. By the definition of $q_u$, we have
\begin{equation}\label{sm:loc-ode}
 R_u\Psi_u=x^\delta\chi\left(\frac{X_u\Psi_u'}{x^\delta\chi}\right)'+[P(x^2)-V(x)]\Psi_u \,.
\end{equation}
Substituting Eq.~\eqref{sm:plane-terms} and its counterpart under $s\leftrightarrow\sigma$ into $\mathcal E$, we recover the differential term in Eq.~\eqref{sm:loc-ode} using $\chi'/\chi=2x/(x^2-s^2)+2x/(x^2-\sigma^2)$. The remaining terms on each principal plane give $-V(x)$, while the unpaired direction in odd dimensions contributes $V(0)/W(0)$, with
\begin{equation}\label{sm:loc-P}
 P(0)=V(0)=\frac{K(0)^2}{T(0)}-\frac{4T(0)+2\alpha K(0)}{\beta} \,.
\end{equation}
The partial fraction expansion of $P(y)/[y^\delta W(y)]$ gives $\sum_u C_uP(y_u)=2\rho+\delta P(0)/W(0)$, and hence $\mathcal E/Z=\sum_u C_uR_u$.

For the divergence equation~(4b), we substitute $(A_s)^{x_u}=-C_uZ[sX_u\Psi_u'/\Psi_u+x(K-2\tau X_u)]/(x^2-s^2)$ into $\nabla\cdot A_s$ and eliminate $\Psi_u''$ using Eq.~\eqref{sm:loc-ode}. All terms proportional to $\Psi_u'$ cancel, giving
\begin{equation*}
 \frac{\mathcal D_s}{Z} =2\tau\rho+\frac{\delta G_s(0)}{s^2W(0)} +\sum_u C_u\frac{G_s(y_u)-sR_u}{y_u-s^2} \,,
\end{equation*}
where
\begin{equation*}
G_s(y)=sP(y)-xK'+\left(\delta-\alpha\tau-\frac{4\beta\tau}{\alpha}\right)K +2\tau[xX_0'-(1+\delta)X_0] \,,\qquad x^2=y \,.
\end{equation*}
The mass term drops out because $[x\partial_x-(1+\delta)](X_u-X_0)=0$. Since $G_s(y)$ is a polynomial of degree at most $n+\delta$, its partial fraction expansion gives
\begin{equation*}
 \frac{G_s(y)}{y^\delta W(y)} =2\tau\rho+\frac{\delta G_s(0)}{yW(0)} +\sum_u\frac{C_uG_s(y_u)}{y_u-y} \,.
\end{equation*}
Evaluating this identity at $y=s^2$ and using $G_s(s^2)=F(s)/(s^2-\sigma^2)$, we obtain
\begin{equation}\label{sm:productres}
 \frac{\mathcal E}{Z}=\sum_u C_uR_u \,,\qquad \frac{\mathcal D_s}{Z}=\frac{F(s)}{(s^2-\sigma^2)s^{2\delta}W(s^2)}
 -\sum_u\frac{sC_uR_u}{y_u-s^2} \,.
\end{equation}
Multiplication by $Z$ extends both identities through zeros of the separated factors. If $\mathcal E=0$, the interpolation argument following Eq.~(10) determines the separation constants such that $R_u=0$ for every $u$. The divergence conditions $\mathcal D_s=\mathcal D_\sigma=0$ then reduce to $F(s)=F(\sigma)=0$. Thus, for nontrivial product solutions on regular polarization branches, Eq.~(4) is equivalent to
\begin{equation}\label{sm:loc-pol}
 R_u\Psi_u=0\quad(u=1,\ldots,n),\qquad v(x)\mid F(x) \,.
\end{equation}

\section{Coincident and zero spins}\label{sm:spins}
\emph{Rescaled latitudes.---}We group the indices $i$ according to the limiting values $C_I$ of $a_i^2$. Within each group $I$, we set $C=C_I$ and $a_i^2=C+\kappa d_i$, with distinct $d_i$ and $\kappa\to0^+$. We take $a_i\ge0$ by reversing $\phi_i$ and $m_i$ together if necessary. For $C=0$, we take $d_i>0$ on the rotation planes and include the unpaired direction with $a_n=d_n=0$ in even dimensions. At fixed $y$, the terms in the latitude equation combine into a single term for each group. To retain the latitudes that approach $C$, we set $t_*=(y-C)/\kappa$ and multiply the equation by $\kappa$ before taking the limit. The surviving and rescaled latitudes then satisfy, respectively,
\begin{equation}\label{sm:latitudes}
 \sum_I\frac{b_I}{y-C_I}=0 \,,\qquad \sum_{i\in I}\frac{b_i}{t_*-d_i}=0 \,,
\end{equation}
where $b_I=\sum_{i\in I}b_i$. For $b_i>0$, the roots of the two equations interlace the $C_I$ and the $d_i$, respectively, giving $|I|-1$ rescaled latitudes per group and $n-1$ latitudes in total.

The inverse transformation
\begin{equation*}
 b_i=\frac{\prod_{u<n}(a_i^2-y_u)}{\prod_{j\ne i}(a_i^2-a_j^2)}
\end{equation*}
has a smooth limit since both the numerator and denominator contain $|I|-1$ factors of order $\kappa$ for $i\in I$. On each principal plane with $x_u^2\to C$, the polarization tensors $B_s$ and $B_\sigma$ remain regular if and only if $\chi(\sqrt C)\ne0$.

\emph{Angular equations.---}Assume that $P_\kappa(y)$ has a finite limit $P(y)$ at fixed $y$. For the radial coordinate and the latitudes that require no rescaling, Eq.~(12) retains its form with the limiting rotation parameters and $P(y)$. We now consider each group $I$ with shrinking intervals, as well as the case of a single zero spin in odd dimensions. Let $I_{\rm rot}=\{i\in I:i\le p\}$, $M=|I_{\rm rot}|$ and $h_I=|I|-M$, so that $h_I=1$ only for $C=0$ in even dimensions. With $a_j$ denoting the limiting rotation parameters, define
\begin{equation}\label{eq:sm4-data}
 \begin{gathered}
 F_I(t_*)=\prod_{i\in I_{\rm rot}}(t_*-d_i) \,,\quad G_I=(1-\gamma C)\prod_{\substack{1\le j\le p\\j\notin I}}(C-a_j^2) \,,\quad (e,W_I)=
 \begin{cases}
 \displaystyle\left(M-2, \sum_{i\in I_{\rm rot}}\frac{\sqrt C\,m_i}{t_*-d_i}\right),& C>0 \,,\\
 \displaystyle\left(M-1, \sum_{i\in I_{\rm rot}}\frac{\sqrt{d_i}\,m_i}{t_*-d_i}\right),& C=0 \,,
 \end{cases}
 \end{gathered}
\end{equation}
At fixed $t_*$, Eq.~(8) gives $\kappa^{-M}X_0\to G_I F_I$, while $\kappa K/X_0\to W_I$ for $C>0$ and $\sqrt{\kappa}K/X_0\to W_I$ for $C=0$. For a single zero spin in odd dimensions, no latitude interval shrinks, but these limits still determine the constant term of $P$.

For $|I|>1$, let $S(t_*)$ denote the angular factor on each rescaled interval. Using $\partial_x=2x\partial_{t_*}/\kappa$, we write the differential term in Eq.~(12) as
\begin{equation*}
 \frac{4y}{\kappa^2}\chi\left(\frac{X_0 S'}{\chi}\right)' +\frac{2(1-\delta)}{\kappa}X_0 S' \,,
\end{equation*}
where primes denote $t_*$ derivatives. Both the differential term and $K^2/X_0$ are $O(\kappa^e)$, with $e=M-2$ for $C>0$ and $e=M-1$ for $C=0$. Since $\chi(\sqrt C)\ne0$, we have $\partial_{t_*}\log\chi=O(\kappa)$ and $\kappa^{-e}(V-K^2/X_0)\to0$. Dividing Eq.~(12) by $\kappa^e$ and taking the limit gives
\begin{equation}\label{eq:sm4-inner}
 \begin{aligned}
 4CG_I(F_I S')'+(\widehat P_C-G_I F_I W_I^2)S&=0 \,, && C>0 \,,\\
 4t_*G_I(F_I S')'+2(1-\delta)G_I F_I S'+(\widehat P_0-G_I F_I W_I^2)S&=0 \,, && C=0 \,,
 \end{aligned}
\end{equation}
where $\widehat P_C(t_*)=\lim_{\kappa\to0}\kappa^{-e}P_\kappa(C+\kappa t_*)$. Both equations are regular on each open rescaled interval.

\emph{Matching the polynomials.---}Expanding $P_\kappa$ about $y=C$ gives
\begin{equation*}
 \frac{P_\kappa(C+\kappa t_*)}{\kappa^e} =\sum_{j=0}^{p}\kappa^{j-e}\frac{P_\kappa^{(j)}(C)}{j!}\,t_*^j \,.
\end{equation*}
A finite limit requires $P_\kappa^{(j)}(C)=O(\kappa^{e-j})$ for $j<e$, so $(y-C)^e$ divides $P(y)$. The terms with $j>e$ vanish in the limit. Thus $\widehat P_C$ has degree at most $e$, with the coefficient of $t_*^e$ fixed by $P^{(e)}(C)/e!$.

In odd dimensions with $M\ge1$ zero spins, evaluating the limits above at $t_*=0$ gives $\kappa^{-M}T(0)\to G_I F_I(0)$ and $\sqrt{\kappa}K(0)/T(0)\to W_I(0)$. Hence only $K(0)^2/T(0)$ in Eq.~\eqref{sm:loc-P} contributes to the limit of $\kappa^{1-M}P_\kappa(0)$. For $I=\{i\}$, $F_I(0)W_I(0)^2=-m_i^2$. We therefore find
\begin{equation}\label{eq:sm4-zero}
 P(0)= \begin{cases}
 -G_I m_i^2,& I=\{i\} \,,\\
 0,& M\ge2 \,, \end{cases}
 \qquad \widehat P_0(0)=G_I F_I(0)W_I(0)^2\quad(M\ge2) \,.
\end{equation}

For each group with shrinking intervals, the coefficients of $t_*^j$ with $0\le j<e$ in $\widehat P_C$ replace the $e$ constrained Taylor coefficients of $P$ at $C$. In odd dimensions the prescribed constant term is counted once, in $\widehat P_0$ for $M\ge2$ zero spins and in $P$ otherwise. Since the coefficient of $y^p$ in $P$ is fixed at $-2\rho$, this leaves $p-\delta=n-1$ independent separation constants.

Conversely, given polynomials satisfying these conditions, we construct $P_\kappa$ by imposing
\begin{equation*}
 P_\kappa^{(j)}(C)=\kappa^{e-j}\widehat P_C^{(j)}(0) \,, \qquad 0\le j<e \,.
\end{equation*}
In odd dimensions, we prescribe $P_\kappa(0)$ by Eq.~\eqref{sm:loc-P}, replacing the condition at $C=j=0$ whenever it occurs. There are at most $\sum_I e+\delta\le p$ conditions, with the sum over groups with shrinking intervals. Hermite interpolation thus gives a correction $P_\kappa-P$ of degree less than $p$ that tends coefficientwise to zero.

\emph{Equivalence of the equations.---}For arbitrary products in the rescaled coordinates, the left-hand sides of Eq.~\eqref{sm:productres} have finite limits by smoothness of the background and regularity of $B_s,B_\sigma$. At a rescaled latitude $y_u=C+\kappa t_*$, the product $W'(y_u)=\prod_{v\ne u}(y_u-y_v)$ contains $|I|-2$ factors of order $\kappa$. At $C=0$, $y_u^\delta$ contributes a further factor $\kappa^\delta$. Thus $y_u^\delta W'(y_u)$ scales as $\kappa^e$ in both cases.

It follows that $\kappa^e C_u$ has a finite nonzero limit, while $\kappa^{-e}R_u$ tends to the left-hand side of Eq.~\eqref{eq:sm4-inner} divided by $S$. The identities in Eq.~\eqref{sm:productres} therefore retain their form with each $C_uR_u$ replaced by its limit, repeated roots counted with multiplicity in $W$, and $F$ evaluated with $P$.

To prove uniqueness, fix $s,\sigma$ and the interior coordinates. Suppose two choices of separation constants give the same residuals. Their difference $\Delta\widehat P_C$ vanishes at the $|I|-1$ rescaled latitudes and, for $C=0$ in odd dimensions, also at zero by Eq.~\eqref{eq:sm4-zero}. These $e+1$ distinct zeros imply $\Delta\widehat P_C=0$ since its degree is at most $e$. Matching then forces $\Delta P$ to vanish to order at least $e+1\ge|I|-1$ at $C$. Including the radial and surviving latitude coordinates gives at least $n$ zeros counted with multiplicity. Since $\deg\Delta P<p\le n$, we have $\Delta P=0$.

The $n$ residuals thus depend on $n-1$ independent separation constants. The wave identity in Eq.~\eqref{sm:productres} gives the only linear relation among their variations, with all weights nonzero. Hence any $n-1$ separated equations determine the constants, and $\mathcal E=0$ enforces the remaining equation. Varying the omitted coordinate leaves the constants unchanged. The divergence conditions then reduce to $v(x)\mid F(x)$. The converse follows from the same identities, which extend through zeros of the factors after multiplication by $Z$.

\emph{Independence of the offsets.---}For modes smooth at the axes, we now show that the allowed values of the separation constants entering the radial equation are independent of $d_i$. Let $\eta_I=0,1$ denote even and odd reflection parity, respectively, in the unpaired coordinate. Set $\eta_I=0$ if $h_I=0$. Factoring out the endpoint behavior in Eq.~\eqref{eq:sm4-inner} gives the Heine--Stieltjes equation~\cite{Volkmer:1999,Volkmer:2006},
\begin{equation}\label{sm:heine}
S(t_*) =t_*^{\eta_I/2}\prod_{\substack{i\in I\\i\le p}}|t_*-d_i|^{|m_i|/2}f_I(t_*) \,,\qquad 
0=f_I''+\sum_{j\in I}\frac{\rho_j}{t_*-d_j}f_I'  +\frac{\widetilde Q_I(t_*)}{t_*^{h_I}F_I(t_*)}f_I \,,
\end{equation}
where $\rho_i=|m_i|+1$ on the rotation planes and $\rho_n=\eta_I+1/2$ on the unpaired direction. The endpoint factors cancel the double poles, and Eq.~\eqref{eq:sm4-zero} removes the extra pole at zero for $C=0$ in odd dimensions. Thus $\deg\widetilde Q_I\le |I|-2$. At fixed $P$, the free coefficients of $\widehat P_C$ allow $\widetilde Q_I$ to vary by an arbitrary polynomial of degree less than $|I|-2$.

The exponents at $t_*=d_j$ are $0$ and $1-\rho_j$. Smoothness and the prescribed parity select the unique analytic solution up to normalization. After normalization, the factors on adjacent intervals continue into one another. The resulting $f_I$ is single-valued around every finite singularity and extends to an entire function. Since infinity is a regular singular point, $f_I$ has at most polynomial growth and is therefore a polynomial.

Together with the $M$ azimuthal angles, the rescaled latitudes $t_k$ in Eq.~\eqref{sm:latitudes} locally parametrize $S^{2M+h_I-1}$. They are sphero-conal coordinates for the normalized direction cosines $\sqrt{b_j/b_I}$, with $b_j/b_I=\prod_k(d_j-t_k)\big/\prod_{i\in I\setminus\{j\}}(d_j-d_i)$. Removing the Fourier phase and the parity and endpoint factors reduces the Euclidean Laplacian to $4\sum_{i\in I}(b_i\partial_{b_i}^2+\rho_i\partial_{b_i})$ before restriction to $b_I=1$. By Theorem~3.3 of Ref.~\cite{Volkmer:1999}, restoring these factors gives a spherical harmonic basis at fixed $m_i,\eta_I$ for every choice of distinct $d_i$.

For $\deg f_I=N$, the harmonic degree is $\ell_I=\sum_{i\in I,\,i\le p}|m_i|+\eta_I+2N$. Comparing the leading powers of $t_*$ in Eq.~\eqref{eq:sm4-inner} gives
\begin{equation}\label{sm:group-eigenvalues}
 \frac{P^{(e)}(C)}{e!}= \begin{cases}
 C G_I\left[\left(\sum_{i\in I}m_i\right)^2-\ell_I(\ell_I+2M-2)\right],& C>0 \,,\\
 -G_I\ell_I(\ell_I+2M-1-\delta),& C=0 \,.
 \end{cases}
\end{equation}
For a single zero spin in odd dimensions, the second line with $e=0$ and $\ell_I=|m_i|$ reproduces Eq.~\eqref{eq:sm4-zero}. Neither expression depends on $d_i$. Smoothness at $b_I=0$ requires $b_I^{\ell_I/2}$ times a smooth amplitude, independently of the basis. Thus the $d_i$ select a spherical harmonic basis within each group without changing the allowed values of $(P,s,\sigma)$, even for complex $\omega$.

\emph{Regular double root.---}Finally, set $s=s_*+\varepsilon$ and $\sigma=s_*-\varepsilon$, with $s_*\ne0$ and $B_{s_*}$ regular. Since $B_\sigma-B_s=2\varepsilon B_sB_\sigma$, the one-form $U=(B_s+B_\sigma)\dd Z+2B_sB_\sigma\zeta Z$ remains regular as $\varepsilon\to0$. The metric perturbation $h$ can have at most a simple pole in $\varepsilon$, which its symmetry under $ s\leftrightarrow\sigma$ excludes.

For a product satisfying the limiting differential equations, extend the polynomial data evenly in $\varepsilon$ by the interpolation above. The separated residuals are then $O(\varepsilon^2)$. Taking the sum and difference of the two divergence identities in Eq.~\eqref{sm:productres} gives
\begin{equation}\label{sm:double}
\lim_{\varepsilon\to0} \big(\nabla\cdot U,\varepsilon(\mathcal D_s-\mathcal D_\sigma)\big) =\frac{Z}{2s_*} 
\left.\left(\frac{\dd}{\dd x}\frac{F(x)}{x^{2\delta}W(x^2)}, \frac{F(x)}{x^{2\delta}W(x^2)}\right)\right|_{x=s_*} \,,
\end{equation}
where $F$ is evaluated at $\alpha=2s_*$ and $\beta=s_*^2$. Both limits vanish if and only if $F(s_*)=F'(s_*)=0$, or equivalently $(x-s_*)^2\mid F(x)$. Since both combinations on the left are even and analytic in $\varepsilon$, this implies $\mathcal D_s,\mathcal D_\sigma=O(\varepsilon)$. Equations~\eqref{sm:loc-ad}, \eqref{sm:loc-div} and~\eqref{sm:offshell} then yield a transverse traceless solution of the linearized Einstein equations at the double root.

\section{Counting the polarization branches}\label{sec:polarization-count}
For arbitrary integers $m_i$ and generic $(a_i,\omega,\lambda_j)$, we show that Eq.~(13) admits $D(D-3)/2$ distinct unordered pairs $\{s,\sigma\}$ with $s\sigma(s^2-\sigma^2)\ne0$. We impose no angular or radial boundary conditions in this count.

\emph{Polynomial equations.---}We first count ordered pairs $(s,\sigma)$. Since $s$ and $\sigma$ are distinct and nonzero, the divisibility condition $v(x)\mid F(x)$ is equivalent to
\begin{equation}\label{eq:odd-polarization-system}
 G(s,\sigma)=G(\sigma,s)=0 \,,\qquad G(s,\sigma)=\left(\frac{\sigma}{s}\right)^\delta F(s) \,.
\end{equation}
In odd dimensions, $P(0)$ contains a term proportional to $1/\beta=1/(s\sigma)$ according to Eq.~\eqref{sm:loc-P}. Since $P(s^2)$ enters $F(s)$ through $sP(s^2)$, multiplying $F(s)$ by $\sigma$ removes the remaining denominator. The resulting polynomial vanishes at $s=0$ and is therefore divisible by $s$. Thus $G$ is polynomial in both even and odd dimensions. The leading terms of $P$ and $X_0$ combine to give $2\rho\alpha\beta s^{2p}$ in $F(s)$. Using $K(s)=\Omega_*s^{2p}+\cdots$ with $\Omega_*=\omega-\gamma\sum_i a_i m_i$, we find that the coefficient of $s^D$ in $G$ is $\sigma^\delta[2\rho\sigma-(D-1)\Omega_*]$. For generic parameters, $T(0)$, $K(0)$ and $\Omega_*$ are nonzero.

The degrees of $G$ in $s$ and $\sigma$ are $D$ and $2+\delta$, respectively. Thus the two curves in $\mathbb P^1\times\mathbb P^1$ have bidegrees $(D,2+\delta)$ and $(2+\delta,D)$. Provided they have no common component, B\'ezout's theorem gives $D^2+(2+\delta)^2$ intersections counted with multiplicity. We verify this condition below and subtract the intersections on $s=\pm\sigma$, on the axes and at infinity.

\emph{Intersections on $s=\pm\sigma$.---}The two polynomials agree on both lines, so their difference is divisible by $s^2-\sigma^2$. To determine the multiplicities, we vary the coefficient $c=(-1)^{n-2}\lambda_{n-1}$ of $y^\delta$ in $P(y)$. We have
\begin{equation}\label{sm:count-var}
 E=\frac{G(s,\sigma)-G(\sigma,s)}{s^2-\sigma^2} \,,\quad \partial_c G(s,\sigma)=\beta^\delta s(s^2-\sigma^2) \,,\quad \partial_c E=\beta^\delta\alpha \,.
\end{equation}
On $G(s,\sigma)=0$, the second equation reduces to $(s-\sigma)(s+\sigma)E=0$. Each line has bidegree $(1,1)$ and contributes $D+2+\delta$ intersections. Since multiplicities add over the factors, it remains to determine the additional contribution from $E$ on these lines.

At finite $s=\sigma\ne0$, $G(s,s)$ is independent of $c$ whereas $\partial_c E\ne0$. Hence $E$ is generically nonzero at every such intersection. On $s=-\sigma$, direct substitution gives
\begin{equation*}
 G(s,-s)=4(-1)^\delta s^2K(s) \,,\qquad E(s,-s)=2\delta K(s) \,.
\end{equation*}
Hence $(2\beta E-\delta G)/(s+\sigma)$ is polynomial. On $s=-\sigma$, its derivative with respect to $c$ is $2(1+\delta)\beta^{1+\delta}$ by Eq.~\eqref{sm:count-var}. The quotient is therefore generically nonzero at every nonzero root of $K$. Along $G=0$ near each such root, $E$ equals $s+\sigma$ times a nonvanishing factor. This adds $2p$ intersections since $\deg K=2p$ and $K(0)\ne0$.

At the origin, $E(0,0)=2K(0)\ne0$ in odd dimensions. In even dimensions, $E/(s+\sigma)$ is polynomial and generically nonzero there since $\partial_c[E/(s+\sigma)]=1$. The double zero of $G(s,-s)$ at the origin therefore adds $2(1-\delta)$ intersections.

At $(\infty,\infty)$, set $u=1/s$, $v=1/\sigma$ and $\widetilde G(u,v)=u^Dv^{2+\delta}G(1/u,1/v)$. Expanding about $u=v=0$ gives
\begin{equation*}
 \frac{\widetilde G(u,v)-\widetilde G(v,u)}{u^2-v^2} =2(D-2)\Omega_*+O(|u|+|v|) \,.
\end{equation*}
Thus the two lines account for the full multiplicity at infinity. All intersections on $s=\sigma$ are isolated, which excludes a common component since every curve in $\mathbb P^1\times\mathbb P^1$ meets the diagonal.

\emph{Axes and points at infinity.---}By symmetry, we need only consider $s=\infty$ and $s=0$ with finite $\sigma$, excluding the origin. At $s=\infty$, both leading coefficients in $s$ must vanish. The first is independent of $c$, while the derivative of the second with respect to $c$ is $-\sigma^{1+\delta}$. Thus they generically have no common zero for $\sigma\ne0$. At $\sigma=0$, the first coefficient is nonzero in even dimensions and the second equals $-K(0)^2/T(0)$ in odd dimensions.

At $s=0$ in even dimensions, $G(0,\sigma)=-\sigma[2T(0)+\sigma K(0)]$ and $\partial_c G(\sigma,0)=\sigma^3$, so there is generically no intersection away from the origin. In odd dimensions, setting $\sigma_0=-2T(0)/K(0)$ gives
\begin{equation}\label{sm:axis}
G(s,\sigma)=-\frac{\sigma K(0)^2}{T(0)}(\sigma-\sigma_0)^2-2sK(0)(\sigma-\sigma_0)+O(s^2) \,,\qquad
G(\sigma,0)=-2\sigma K(0)(\sigma-\sigma_0) \,.
\end{equation}
Since $\partial_\sigma G(\sigma,0)|_{\sigma=\sigma_0}=4T(0)\ne0$, the equation $G(\sigma,s)=0$ determines $\sigma(s)$ near $(0,\sigma_0)$. Equation~\eqref{sm:count-var} gives $\partial_c\sigma'(0)=-\sigma_0^4/[4T(0)]$. By Eq.~\eqref{sm:axis}, the coefficient of $s^2$ in $G(s,\sigma(s))$ is $2K(0)[\sigma'(0)]^2$ plus terms at most linear in $c$. It is therefore generically nonzero, so $(0,\sigma_0)$ and $(\sigma_0,0)$ each have multiplicity two.

Subtracting the excluded intersections and dividing by two for the exchange $s\leftrightarrow\sigma$ gives the number of unordered regular pairs counted with multiplicity,
\begin{equation}\label{eq:polarization-count}
 \frac{1}{2}\Big[ D^2+(2+\delta)^2 -\underbrace{2(D+2+\delta)}_{s=\pm\sigma} -\underbrace{\big[2p+2(1-\delta)\big]}_{\text{extra on }s=-\sigma} -\underbrace{4\delta}_{\text{axes}} \Big] =\frac{D(D-3)}{2} \,,
\end{equation}
where we used $2p=D-2+\delta$.

\emph{Simplicity of the regular intersections.---}For $D\ge6$, Eq.~(11) shows that the coefficients of $y^\delta$ and $y^{\delta+1}$ in $P$ can be varied independently. Equation~\eqref{eq:odd-polarization-system} is linear in these two coefficients, with determinant
\begin{equation*}
 \beta^{2\delta}(s^2-\sigma^2)^2
 \begin{vmatrix}
       s & s^3\\
 -\sigma & -\sigma^3
 \end{vmatrix} =\beta^{2\delta+1}(s^2-\sigma^2)^3\ne0 \,.
\end{equation*}
The two equations thus determine these coefficients as rational functions of $(s,\sigma)$. By Eq.~\eqref{eq:polarization-count}, regular solutions exist for generic values of the two coefficients. Their Jacobian with respect to $(s,\sigma)$ cannot vanish identically, since otherwise the two coefficients would satisfy a polynomial relation and could not be varied independently. The zero set of the Jacobian and its image both have dimension at most one. Since the coefficient matrix is invertible, the two equations are locally equivalent to setting these rational functions equal to the prescribed coefficients. Hence all regular intersections are simple for generic parameters.

In $D=5$, Eq.~(11) gives $P(y)=-2\rho y^2+\lambda_1 y+V(0)$, so $\lambda_1$ is the only independent separation constant. As shown in Sec.~\ref{sm:FJ}, introducing $\nu$ through $\beta\nu=\alpha k_w-2a_1a_2$ allows us to rewrite the polarization conditions~(13) as the linear system~\eqref{sm:fj-rem} for $\alpha$ and $\beta$. For a given $\nu$, the first and third rows uniquely determine $\alpha$ and $\beta$ unless $\Omega_*\nu+2\gamma k_w=0$. In this exceptional case, compatibility requires $k_w(\ell+\nu^2/4)=6a_1a_2\Omega_*$, which fixes a nongeneric value of $\lambda_1$. For generic parameters, the second row therefore reduces to a quintic equation for $\nu$ obtained by setting the determinant of the matrix in Eq.~\eqref{sm:fj-rem} to zero. Setting $\nu=\sqrt{\lambda_1}\,z$ and multiplying this determinant by $36/\lambda_1^{5/2}$ gives the limiting polynomial $z(z^2+1)(z^2+4)$ as $\lambda_1\to+\infty$. Its five roots are distinct, so the quintic generically has five simple roots. Since $\beta\ne0$, the last row of Eq.~\eqref{sm:fj-rem} uniquely determines $\nu$ from $\alpha,\beta$, making the elimination locally reversible and preserving multiplicities. The change of variables from $(s,\sigma)$ to $(\alpha,\beta)$ also has a nonzero Jacobian $s-\sigma$. Hence all regular intersections are simple.

\section{Weyl curvature and independence modulo gauge}\label{sm:null}
\emph{Factorization.---}We first derive Eq.~(14) for nonzero rotation parameters of pairwise distinct magnitudes. Let $N_x$ and $N_z$ be null eigenvectors of $J$ with eigenvalues $x$ and $z$ in the radial and latitude planes, respectively, normalized by $\zeta_a N_x^a=\zeta_a N_z^a=1$. Subscripts $x,z$ on tensors denote contractions with these vectors. For $x=x_u$, Eq.~\eqref{sm:frame} gives

\begin{equation}\label{sm:null-ops}
 N_x=\partial_x+\ii\frac{T(x)}{X_u}\mathsf L(x^2) \,,\qquad D_x=\partial_x+\frac{K}{X_u} \,,\qquad \mathcal T_x=\frac{vD_x^2-v'D_x+2}{v^2} \,,
\end{equation}
and similarly for $z$. On Fourier modes, $N_x$ acts as $D_x$. For $x=-x_u$, we reflect the arguments of both $\Psi_u$ and $X_u$, including the mass term.

Differentiating $JN_z=zN_z$ along $N_x$ and using the CCKY equation gives $(J-zI)\nabla_{N_x}N_z=-N_x$. Together with $[N_x,N_z]=0$, the normalization and the Killing equation for $\zeta$, this yields $\nabla_{N_x}N_x=\nabla_{N_z}N_z=0$ and $\nabla_{N_x}N_z=\nabla_{N_z}N_x=(N_z-N_x)/(x-z)$. Thus $R(N_x,N_z)N_x=R(N_x,N_z)N_z=0$. Since the background is Einstein and $N_x,N_z$ span a totally null plane, we have $\delta C_{xzxz}=\delta R_{xzxz}$ and $C(N_x,N_z,N_x,V)=C(N_x,N_z,N_z,V)=0$ for any vector $V$. The Leibniz rule then gives $(\mathcal L_Y C)_{xzxz}=0$ for any vector field $Y$, establishing the gauge invariance of $\delta C_{xzxz}$.

Equation~(2) gives $A_s(N_x)=(D_x-2\tau)Z/(s-x)$ and hence $U_x=(2-v'D_x)Z/v$. Contracting Eq.~\eqref{sm:loc-ad} with the null vectors gives
\begin{equation}\label{sm:null-h}
h_{xx}=\mathcal T_x Z \,,\qquad 2(\alpha-x-z)h_{xz}=D_xU_z+D_zU_x-2\frac{U_z-U_x}{x-z} \,.
\end{equation}
Varying the curvature and substituting Eq.~\eqref{sm:null-h}, we obtain
\begin{equation}\label{sm:null-factor}
 \delta C_{xzxz}=\left(D_xD_z+\frac{2}{(x-z)^2}\right)h_{xz} -\frac{x-z}{2}\left[D_x^2\left(\frac{h_{zz}}{x-z}\right)+D_z^2\left(\frac{h_{xx}}{x-z}\right)\right] =-\frac{(x-z)^2}{2}\mathcal T_x\mathcal T_z Z \,.
\end{equation}
The last step uses the product rule, $v(x)-v(z)=(x-z)(x+z-\alpha)$ and a common integrating factor for $D_x,D_z$. This identity holds for any Fourier mode and extends by continuity to $2x=\alpha$, $2z=\alpha$ or $x+z=\alpha$ wherever the reconstruction is regular.

\emph{Injectivity.---}Any solution of Eq.~(12) annihilated by $\mathcal T_x$ has the form $\Psi=e^{-I}\widetilde\Psi$ in Eq.~(15), with $I'=K/X_u$. Upon substituting $\Psi=e^{-I}\widetilde\Psi$ into Eq.~(12), the $K^2/X_u$ terms from $X_u\Psi''$ and $-V\Psi$ cancel. Removing $e^{-I}$ leaves a rational identity, which we may expand at infinity even for a finite latitude interval. With $\Omega_*$ as in Sec.~\ref{sec:polarization-count} and $\Xi_*=1+\gamma\sum_i a_i^2$, we have $K=\Omega_*x^{2p}+\cdots$ and $X_u=-\gamma x^{2p+2}+\Xi_*x^{2p}+\cdots$. The terms of order $x^{2p+2}$ cancel, and the coefficients of $x^{2p+1}$ and $x^{2p}$ give
\begin{equation}\label{sm:null-kernel}
 \begin{pmatrix}
 \gamma & -\Omega_*\\
 (D-4)\Omega_* & (D-1)(\alpha\Omega_*+2\beta\gamma)-\lambda_1-2(D-3)\Xi_*
 \end{pmatrix}
 \begin{pmatrix}c_1\\c_2\end{pmatrix}=0 \,,
\end{equation}
where we used the first row to simplify the second. The determinant is
\begin{equation}\label{sm:null-B}
 \mathcal B=(D-4)\Omega_*^2+\gamma\big[(D-1)(\alpha\Omega_*+2\beta\gamma)-\lambda_1-2(D-3)\Xi_*\big] \,.
\end{equation}
If $\mathcal B\ne0$, then $c_1=c_2=0$, so $\mathcal T_x$ and $\mathcal T_z$ are injective on their respective solution spaces. By Eq.~\eqref{sm:null-factor}, the $2^n$ products formed from two independent local solutions per coordinate give linearly independent functions $\delta C_{xzxz}[Z]$. Since this component vanishes for pure gauge perturbations, the reconstructed metric perturbations are linearly independent modulo gauge. For $\gamma=0$, $\mathcal B=(D-4)\omega^2$. For $\gamma\ne0$, the first row fixes $c_1$ in terms of $c_2$, so each kernel has dimension at most one even when $\mathcal B=0$.

\emph{Arbitrary spins.---}For any rotation parameters, integers $m_i$ and $\omega\in\mathbb C\setminus\{0\}$, we now construct a regular branch on which the $2^n$ local products give linearly independent perturbations modulo gauge.

Let $M_0$ count the vanishing spins. To satisfy the matching conditions of Sec.~\ref{sm:spins}, choose a monic polynomial $\mathcal R(y)$ of degree $p-1$ with a zero of exact order $e$ at each $C$ with shrinking intervals, taking $\mathcal R(C)\ne0$ for $e=0$. In odd dimensions with $M_0\le1$, also impose a simple zero at $y=0$. The sum of $e$ over the shrinking groups is at most $p-1$, and at most $p-2$ for $M_0\le1$. Place any remaining zeros at negative values and set
\begin{equation}\label{sm:trial-P}
 P(y)=(\lambda-2\rho y)\mathcal R(y)+
 \begin{cases}
 \dfrac{P(0)\mathcal R(y)}{y\mathcal R'(0)} \,,& \delta=1 \text{ and } M_0\le1 \,,\\
 0 \,,&\text{otherwise} \,.
 \end{cases}
\end{equation}
The extra term enforces $P(0)$ as prescribed by Eq.~\eqref{sm:loc-P} or~\eqref{eq:sm4-zero}. In both cases, $\lambda_1-\lambda$ depends only on $\rho$ and $\mathcal R$. Take $\widehat P_C(t_*)=P^{(e)}(C)t_*^e/e!$ on each rescaled interval, adding the constant in Eq.~\eqref{eq:sm4-zero} for $C=0$, $\delta=1$ and $M_0\ge2$. This preserves the leading coefficient since then $e\ge1$.

\emph{Solving the polarization conditions.---}Take $\beta>0$ large and let $s,\sigma$ be the roots of $v$. The sum $\mathscr A(\alpha,\beta)=\sum_{z=s,\sigma}F(z)/[\alpha z\mathcal R(z^2)]$ eliminates $\lambda$ since its coefficient is $(2s-\alpha)+(2\sigma-\alpha)=0$. For $|\alpha|\le c\sqrt\beta$ with $0<c<2$, both roots have magnitude comparable to $\sqrt\beta$. The odd Laurent expansion gives $\sum_{z=s,\sigma}K(z)/[z\mathcal R(z^2)]=\alpha[\Omega_*+O(\beta^{-1})]$, so the apparent pole of $\mathscr A$ at $\alpha=0$ is removable. Using $z(\alpha-z)=\beta$ in Eq.~(13), we obtain
\begin{equation*}
 \begin{split}
 \frac{F(z)}{\alpha z\mathcal R(z^2)} &=(2z-\alpha)\big[\lambda-(D-2)\Omega_*z\big]+2\rho\beta z
 -\frac{\alpha^2+4\beta}{\alpha}\frac{K(z)}{z\mathcal R(z^2)}+O(\sqrt\beta) \,,\\
 \mathscr A(\alpha,\beta) &=2\rho\alpha\beta+\Omega_*\big[4(D-3)\beta-(D-1)\alpha^2\big]+O(\sqrt\beta) \,.
 \end{split}
\end{equation*}

For $\gamma=0$, setting $\alpha=A\sqrt\beta$ gives $\mathscr A/\beta\to\omega[4(D-3)-(D-1)A^2]$ for $|A|<2$. For $\gamma\ne0$ and bounded $\alpha$, $\mathscr A/\beta\to2\rho\alpha+4(D-3)\Omega_*$. Both limits are locally uniform, so Rouch\'e's theorem gives a zero near the positive root in $A$ or the unique root in $\alpha$, respectively.

When $\gamma\ne0$ and $\Omega_*=0$, the limiting root is zero. To check that $\alpha\ne0$ for large finite $\beta$, we use $\partial_\alpha s=\partial_\alpha\sigma=1/2$ at $\alpha=0$ to obtain
\begin{equation}\label{sm:Ezero}
 \mathscr A(0,\beta)=4\left[\left(\delta-1-2y\frac{\mathcal R'(y)}{\mathcal R(y)}\right)\frac{K(\sqrt y)}{\mathcal R(y)}\right]_{y=-\beta} \sim-4(D-3)\frac{K(\ii\sqrt\beta)}{\mathcal R(-\beta)} \,.
\end{equation}
For $\gamma\ne0$, $K(1/\sqrt\gamma)=\omega T(1/\sqrt\gamma)\ne0$ since $\Xi_i>0$. Thus $K$ is a nonzero polynomial and $\mathscr A(0,\beta)\ne0$ for sufficiently large $\beta$. Applying Cauchy's estimate to the $O(\sqrt\beta)$ remainder on the disk above gives $\partial_\alpha\mathscr A=2\rho\beta+O(1)$ for bounded $\alpha$.

Since $\partial_\lambda F(s)=\alpha(s-\sigma)s\mathcal R(s^2)\ne0$, $F(s)=0$ fixes $\lambda$ and $\mathscr A=0$ implies $F(\sigma)=0$. We find
\begin{equation}\label{sm:lambda-growth}
 \gamma=0:\,\, \alpha\sim 2\sqrt{\frac{(D-3)\beta}{D-1}} \,,\quad \lambda\sim\frac{2(D-2)\omega\beta}{\alpha} \,;\qquad
 \gamma\ne0:\,\, \alpha\sim\frac{2(D-3)K(\ii\sqrt\beta)}{\rho\beta\mathcal R(-\beta)} \,,\quad \lambda\sim-\frac{D-2}{D-3}\rho\beta \,.
\end{equation}
For $\gamma\ne0$, we obtain the asymptotic expression for $\alpha$ by integrating $\partial_\alpha\mathscr A$ from zero to the selected root and using Eq.~\eqref{sm:Ezero}. Choosing $s\sim\ii\sqrt\beta$ then gives $\lambda=-\rho\beta-2K(\ii\sqrt\beta)/[\alpha\mathcal R(-\beta)]+o(\beta)$. The pair is regular on bounded interior patches for large $\beta$ since both roots grow in magnitude and $s^2\ne\sigma^2$. By Eq.~\eqref{sm:null-B}, $\mathcal B=(D-4)\omega^2$ for $\gamma=0$ and $\mathcal B\sim(D-1)(D-4)\gamma^2\beta/(D-3)$ otherwise.

\emph{The limiting Weyl component.---}If any latitude requires no rescaling, $\mathcal B\ne0$ and Eq.~\eqref{sm:null-factor} prove the claim. Otherwise choose a latitude $z\to\sqrt C$ with $z>0$. Set $(\varepsilon,u)=(\kappa,t_*/(2\sqrt C))$ for $C>0$ and $(\varepsilon,u)=(\sqrt\kappa,\sqrt{t_*})$ for $C=0$. Then $\varepsilon\partial_z\to\partial_u$ and $\varepsilon K/X_0\to W_I$, so $N_*=\lim_{\kappa\to0}\varepsilon N_z$ acts as $\partial_u+W_I$ on Fourier modes. Multiplying Eq.~\eqref{sm:null-factor} by $\varepsilon^2$ and taking the limit gives
\begin{equation}\label{sm:limitweyl}
 \delta C(N_x,N_*,N_x,N_*)=-\frac{(x-\sqrt C)^2}{2v(\sqrt C)} \mathcal T_x(\partial_u+W_I)^2 Z \,.
\end{equation}
Here $\partial_u$ also acts on $W_I$. Gauge invariance follows by smoothness in the rescaled coordinates.

Any angular factor in the kernel has the form $S=e^{-\int W_I\,\dd u}(c_0+c_1u)$. Substituting this expression into Eq.~\eqref{eq:sm4-inner}, we remove the exponential and divide by $\lambda G_I F_I$. As $|\lambda|\to\infty$, only the term proportional to $\widehat P_C$ survives. At any interior point with $t_*\ne0$, the coefficients of $c_0$ and $c_1$ tend to $\mathcal R^{(e)}(C)t_*^e(1,u)/[e!\,G_I F_I(t_*)]$. Since $\mathcal R^{(e)}(C)\ne0$, two distinct such points give independent equations for sufficiently large $\beta$, forcing $c_0=c_1=0$. Both transforms in Eq.~\eqref{sm:limitweyl} are therefore injective, proving independence modulo gauge for all $2^n$ products.

\emph{A restriction at equal spins.---}When two spins coincide, certain smooth tensor modes cannot be reconstructed from a smooth scalar potential, even up to gauge. To see this, orient the azimuths so that $a_1=a_2$. The background and $J$ are then invariant under $U(2)$ acting on $z_j=\sqrt{b_j}e^{\ii\phi_j}$, $j=1,2$. Consequently, both the reconstruction and gauge operators preserve $U(2)$ representations.

On each $S^3$ orbit with $b_1+b_2>0$, consider the one-form $\eta=z_1\,\dd z_2-z_2\,\dd z_1$. Under $U\in U(2)$, we have $\eta\to(\det U)\eta$, so the symmetric tensor $\eta_a\eta_b$ transforms as $(\det U)^2$. The subgroup $\operatorname{diag}(1,e^{\ii\varphi})$ fixes the point $(\sqrt{b_1+b_2},0)$ and acts on this tensor with weight two. At this point, scalars have weight zero and vectors have weights $0,\pm1$. Since $U(2)$ acts transitively on the orbit, the $\det^2$ representation is absent from both smooth scalar potentials and gauge vectors. Thus neither can generate this tensor. In $D=5$, it is the lowest member of the $|K_{\rm W}|=J_{\rm W}+2$ tensor family~\cite{Murata:2008yx,Murata:2008xr}.

\section{Relation to angular symmetry operators}\label{sm:FJ}
\subsection{Multiple spins in arbitrary dimensions}\label{sm:multi}

We show how the separation polynomial $P(y)$ determines the joint angular eigenvalues in Eq.~(16) for given Fourier labels $(\omega,m_i)$. Consider a nonextremal, asymptotically flat MP black hole with nonzero spins of pairwise distinct magnitudes. Let $h=h[Z]$ be the metric perturbation reconstructed from a separated solution $Z$ of Eq.~\eqref{sm:loc-pol} on a regular polarization branch. We first determine how the metric symmetry operators act on $h[Z]$.

\emph{Metric symmetry operators.---}The principal tensor $\mathcal H$ generates a family of Killing--Yano forms $f_j=\star(\mathcal H^{\wedge j}/j!)$, $j=1,\ldots,n-1$. Each $f_j$ gives rise to a pair of second-order symmetry operators $(\mathcal S_j,\mathcal T_j^{\rm cov})$ acting on symmetric rank-two tensors and covectors (one-forms), respectively. In odd dimensions, the Killing--Yano three-form $f_{n-1}$ also generates a pair of first-order symmetry operators $(\mathcal Q,q)$. We denote either pair by $(S,T)$ and treat them simultaneously. Both operators are formally self-adjoint. With $D_{\mathsf K}=\nabla_a(\mathsf K^{ab}\nabla_b)$, both pairs of operators take the common form
\begin{equation*}
 (Tv)_a=(D_{\mathsf K}v)_a+L_a{}^{bc}\nabla_bv_c+\cdots \,,\qquad  (Sh)_{ab}=(D_{\mathsf K}h)_{ab}+2L_{(a}{}^{cd}\nabla_c h_{b)d}+\cdots \,,
\end{equation*}
where the omitted terms contain no derivatives of $v$ or $h$. For any smooth scalar function $\varphi$ and one-form $v$, the operators satisfy $T(\dd\varphi)=\dd(D_{\mathsf K}\varphi)$, $S(\mathcal Gv)=\mathcal G(Tv)$ and $S(g\varphi)=gD_{\mathsf K}\varphi$. Since $\dd\varphi$ can take any covector value at a point, the first identity uniquely determines the zeroth-order term in $T$. The second identity then determines the zeroth-order term in $S$, since $\mathcal Gv$ can likewise take any symmetric rank-two tensor value at a point.

For the second-order pair, we set $\mathsf K=K_j$ and $\eta=K_j\zeta$, where
\begin{equation*}
(K_j)_{ab}=\frac{(f_j)_{aI}(f_j)_b{}^I}{(D-2j-1)!} \,,\qquad  L_{akb}=\frac{2}{(D-2j-1)!} \big[(f_j)_{aI}\nabla_b(f_j)_k{}^I-(f_j)_{bI}\nabla_a(f_j)_k{}^I +2(f_j)_{kI}\nabla_a(f_j)_b{}^I\big] \,.
\end{equation*}
Here $I$ denotes an antisymmetric multi-index of length $D-2j-1$. For the first-order pair in odd dimensions, we have $\mathsf K=0$ and $L_{akb}=(f_{n-1})_{akb}$, and we set $2\eta=\ii\star(\mathcal H^{\wedge n}/n!)$.

\emph{Commutators.---}To determine the action of $S$ on the perturbation $h[Z]$, we first apply $S$ to Eq.~\eqref{sm:loc-ad}. Using $S\mathcal G=\mathcal G T$, we obtain $(\alpha+\operatorname{ad}_J)Sh=\tfrac12\mathcal G(TU)-[S,\operatorname{ad}_J]h$. Since $U=A_s+A_\sigma$, we next apply $T$ to $(sI+J)A_s=\dd Z-2\tau\zeta Z$ and its counterpart under $s\leftrightarrow\sigma$. This introduces two additional terms, $T(\zeta Z)$ and $[T,J]$, which we evaluate together with $[S,\operatorname{ad}_J]$ below. 

For the second-order pairs, expanding $f_j$ in the principal frame gives
\begin{equation*}
 \mathsf K(y)=W(y)(yI-J^2)^{-1} \,,\qquad K_j=(-1)^{j-1}[y^{n-1-j}]\mathsf K(y) \,,\qquad  \eta(y)=\mathsf K(y)\zeta \,,
\end{equation*}
where $[y^{n-1-j}]$ denotes the coefficient of $y^{n-1-j}$ in the large-$y$ expansion of $\mathsf K(y)$. The Killing tensor equation and $\nabla_\zeta\mathsf K=[\nabla\zeta,\mathsf K]=0$ imply that $\eta$ is Killing. Moreover, $\dd W=2J\eta$ and $\dd J=0$ give $\mathcal L_\eta J=0$.

By Hodge duality and $\nabla_vJ=v\wedge\zeta$, the contraction $(f_j)_{aI}\nabla_c(f_j)_b{}^I/(D-2j-1)!$ is the same signed coefficient of
\begin{equation*}
 \frac{\mathsf K_{ab}(J\eta)_c-\mathsf K_{ac}(J\eta)_b+\eta_a(J\mathsf K)_{bc}}{W} \,.
\end{equation*}
Indeed, in the principal frame $e^b\wedge e^c\wedge\zeta$ must supply $e^a$ and one complete principal pair. If these belong to planes $u$ and $k$, the remaining $j-1$ pairs contribute through $W(y)/[(y-y_u)(y-y_k)]$. For an unpaired $e^a$, replace $y-y_u$ by $y$. Combining the three contractions gives the generating function for $L(v)_a{}^b=L_a{}^{cb}v_c$,
\begin{equation*}
 L(v)=\frac{2}{W}\big[J\eta\wedge\mathsf K v-\eta\wedge J\mathsf K v-2(v\cdot\eta)J\mathsf K\big] \,.
\end{equation*}
Using $J^2\mathsf K=y\mathsf K-WI$ and $\nabla_vJ=v\wedge\zeta$, we find
\begin{equation*}
 2\nabla_{\mathsf K v}\zeta+L(v)\zeta=2\nabla_v\eta \,,\qquad
 2\nabla_{\mathsf K v}J+[L(v),J]=2v\wedge\eta \,.
\end{equation*}
For $T=q$, the same identities follow directly from $J\eta=0$, $2\nabla_a\eta_b=-(f_{n-1})_{abc}\zeta^c$ and $J_a{}^d(f_{n-1})_{dkb}=2(g_{ab}\eta_k-g_{ak}\eta_b)$. In both cases $\eta$ is Killing and $\mathcal L_\eta J=0$, so $[\nabla\eta,J]=-\eta\wedge\zeta$.

The product rule now gives $T(\zeta Z)-\zeta D_{\mathsf K}Z=-2(\nabla\eta)\dd Z+ZT\zeta$ and $[T,J]v=2\dd(\eta\cdot v)-2\eta\,(\nabla\cdot v)+Ev$, with $E$ symmetric by formal adjointness. Since $L(v)$ acts on each index separately, the derivative terms in $[S,\operatorname{ad}_J]h$ agree with those in $2\mathcal G(h\eta)-4\eta\odot(\nabla\cdot h)$.

To determine the remaining terms, take $h=\nabla^2\varphi$ and apply $S$ to $\operatorname{ad}_Jh=\mathcal G(J\dd\varphi+\zeta\varphi)-2g\mathcal L_\zeta\varphi$. Using $S(g\varphi)=gD_{\mathsf K}\varphi$, $[D_{\mathsf K},\mathcal L_\zeta]=0$ and $\nabla\cdot h=\dd\Box\varphi$, we obtain
\begin{equation*}
 [S,\operatorname{ad}_J]h-2\mathcal G(h\eta)+4\eta\odot(\nabla\cdot h)
 =\mathcal G(E\dd\varphi+\varphi T\zeta) \,.
\end{equation*}
Taking the adjoint of $S(g\varphi)=gD_{\mathsf K}\varphi$ gives $\operatorname{tr}(Sh)=D_{\mathsf K}\operatorname{tr}h$. Since $\eta$ is Killing, the preceding tensor equation has a trace-free left-hand side. Thus $\nabla\cdot(E\dd\varphi+\varphi T\zeta)=0$ for all $\varphi$. The Hessian terms give $E=0$ and the gradient terms then give $T\zeta=0$. Since all derivatives of $h$ cancel in the commutator identity above, it suffices to verify it for $h=\nabla^2\varphi$, which can take any symmetric tensor value at a point. Collecting these results, we obtain
\begin{equation}\label{sm:fj-comm}
 T(\zeta Z)=\zeta D_{\mathsf K}Z-2(\nabla\eta)\dd Z \,,\quad  [T,J]v =2\dd(\eta\cdot v)-2\eta\,(\nabla\cdot v) \,,\quad [S,\operatorname{ad}_J]h=2\mathcal G(h\eta)-4\eta\odot(\nabla\cdot h) \,.
\end{equation}

\emph{Action on the scalar potential.---}We now apply $T$ to $(sI+J)A_s=\dd Z-2\tau\zeta Z$. Using the first two identities in Eq.~\eqref{sm:fj-comm} and writing $A_s=U-A_\sigma$ leads to the combination $Z_\eta=D_{\mathsf K}Z-2\eta\cdot U$. With $\nabla\cdot A_s=\tau f-w$, $\tau(sI+J)U=A_\sigma+2\tau\dd Z$ and $[\nabla\eta,J]=-\eta\wedge\zeta$, we obtain
\begin{equation*}
 TA_s-A_s[Z_\eta]=2M\eta+2\tau(\nabla\eta)U \,,\qquad
 TU=U[Z_\eta]+4h\eta \,.
\end{equation*}
The second relation follows by adding the first to its counterpart under $s\leftrightarrow\sigma$ and using $M+M^\top=2h$. 

Applying $S$ to Eq.~\eqref{sm:loc-ad} and using the last identity in Eq.~\eqref{sm:fj-comm} with $\nabla\cdot h=0$ gives
\begin{equation*}
 (\alpha+\operatorname{ad}_J)Sh[Z] =\frac12\mathcal G(TU)-2\mathcal G(h\eta) =\frac12\mathcal G U[Z_\eta] =(\alpha+\operatorname{ad}_J)h[Z_\eta] \,.
\end{equation*}
In the principal frame, $\alpha+\operatorname{ad}_J$ acts on each tensor component by multiplication by $\alpha-x-z$, where $x$ and $z$ are the corresponding eigenvalues of $J$. Since $\alpha\ne0$ is constant and the principal coordinates vary independently, this factor cannot vanish throughout any open region. By continuity, we obtain
\begin{equation}\label{sm:fj-transfer}
 Sh[Z]=h[Z_\eta] \,,\qquad Z_\eta=D_{\mathsf K}Z-2\eta\cdot U \,.
\end{equation}
%

\emph{Joint eigenvalues.---}We now evaluate $Z_\eta$ in Eq.~\eqref{sm:fj-transfer} using the separated equations. For the second-order operators, $\mathsf K(y)$ acts on each principal plane by multiplication by $W(y)/(y-y_u)$. Since this factor is independent of $x_u$, it multiplies the corresponding contribution to $\Box Z-2\zeta\cdot U$ without introducing additional derivatives. By Eq.~\eqref{sm:loc-ode} with $R_u=0$, this contribution is $-C_uP(y_u)Z$. In odd dimensions the unpaired direction contributes $P(0)Z/W(0)$ with weight $W(y)/y$. Summing these contributions and using the partial fraction expansion of $P(y)/[y^\delta W(y)]$, we obtain
\begin{equation}\label{sm:fj-gen}
 Z_{\eta(y)}
 =W(y)\left[\sum_{u=1}^n\frac{P(y_u)}{y_u^\delta W'(y_u)(y-y_u)}
 +\frac{\delta P(0)}{yW(0)}\right]Z
 =\frac{P(y)}{y^\delta}Z
 =\left[Q(y)+\frac{\delta P(0)}{y}\right]Z \,.
\end{equation}
Comparing the coefficients of $y^{n-1-j}$ with Eq.~(11) gives $Z_{K_j\zeta}=\lambda_j Z$. By Eq.~\eqref{sm:fj-transfer} and the linearity of the reconstruction, we therefore obtain $\mathcal S_jh=\lambda_jh$.

For the first-order operator in odd dimensions, $\mathsf K=0$ and hence $Z_\eta=-2\eta\cdot U$. Hodge duality gives $J\eta=0$ and $4\eta^2=\prod_u y_u$. Since $e_0$ spans the kernel of $J$, the vector $\eta^a\partial_a$ is proportional to $e_0$. Using Eq.~\eqref{sm:frame} and $T(0)=(-1)^n a_\Pi^2$, we obtain $2\eta^a\partial_a=\pm\ii a_\Pi\mathsf L(0)$. We choose the orientation corresponding to the plus sign. Thus $2\eta\cdot\zeta=a_\Pi$ and $2\eta\cdot\dd Z=-k_w Z$. Since $J\eta=0$ implies $\eta\cdot B_zv=(\eta\cdot v)/z$, Eq.~(2) gives
\begin{equation*}
 Z_\eta=-2\eta\cdot U
 =-\frac{2}{\beta}\big(\alpha\,\eta\cdot\dd Z+2\eta\cdot\zeta\,Z\big)
 =\frac{\alpha k_w-2a_\Pi}{\beta}Z
 =\nu Z \,.
\end{equation*}
Equation~\eqref{sm:fj-transfer} then gives $\mathcal Qh=\nu h$. Using $T(0)=(-1)^n a_\Pi^2$ and $K(0)=(-1)^{n+1}a_\Pi k_w$ in Eq.~\eqref{sm:loc-P}, we obtain
\begin{equation*}
 \nu=\frac{\alpha k_w-2a_\Pi}{\beta} =\frac{(-1)^n P(0)-k_w^2}{2a_\Pi} \,.
\end{equation*}

Let $J_j$ and $F$ denote the angular operators induced on the Weyl components by $\mathcal S_j$ and $\mathcal Q$, respectively, with the normalization fixed above. In five-dimensional Carter coordinates, our choice of orientation gives $2\eta^a\partial_a=\ii\partial_w$. Applying the curvature identities derived in~\cite{Zhao:2026kcs}, we obtain
\begin{equation}\label{sm:fj-odd}
 \begin{aligned}
 J_j\Omega[h]&=\Omega[\mathcal S_jh]=\lambda_j\Omega[h] \,,\qquad j=1,\ldots,n-1 \,,\\
 F\Omega[h]&=\Omega[\mathcal Qh]=\nu\Omega[h] \,,\qquad\quad D\ \text{odd} \,.
 \end{aligned}
\end{equation}
This proves Eq.~(16).

\subsection{Two spins in five dimensions}\label{sm:two}
We now allow for a cosmological constant and reduce the two polarization conditions to a quintic in $\nu$. With $k_P=a_1m_1+a_2m_2-(a_1^2+a_2^2)\omega$ and $k_w=a_2m_1+a_1m_2-a_1a_2\omega$, Eq.~(8) gives $K(x)=\Omega_*x^4+c_*x^2-a_1a_2k_w$, where $c_*=k_P+\gamma a_1a_2(a_2m_1+a_1m_2)$. We write $\ell=\lambda_1+3\Xi_*$. For a given $\nu$, the polarization conditions are equivalent to the linear system
\begin{equation}\label{sm:fj-rem}
 \begin{pmatrix}
 \Omega_*&2\gamma&(\ell+\nu^2/4)/3\\
 -(\lambda_1+\nu^2)/3&2\Omega_*&2c_*-\nu k_w\\
 k_w&-\nu&2a_1a_2
 \end{pmatrix}
 \begin{pmatrix}\alpha\\ \beta\\ -1\end{pmatrix}=0 \,.
\end{equation}
The last row gives the relation $\beta\nu=\alpha k_w-2a_1a_2$. Denoting the left-hand sides of the first two rows by $E_1$ and $E_2$, respectively, and using $x^2\equiv\alpha x-\beta\pmod{v(x)}$, we obtain
\begin{equation}\label{sm:fj-det}
 F(x)\equiv x^2\big[\alpha x(E_2-4\alpha E_1)
 +2\beta(E_2+2\alpha E_1)\big]\pmod{v(x)} .
\end{equation}
Since $v(0)=\beta\ne0$, $v(x)$ and $x^2$ are coprime. The polarization condition therefore requires $v(x)$ to divide the linear polynomial in brackets. As $v(x)$ is quadratic, both coefficients must vanish, giving $E_1=E_2=0$ for $\alpha\ne0$.
The determinant in Eq.~\eqref{sm:fj-rem} must therefore vanish.

For asymptotically flat MP, $\ell=\lambda_1+3$ and the determinant condition becomes
\begin{equation}\label{sm:fj-lambda}
 H(\lambda_1,\nu)=\nu(\nu^2+4\ell)(\nu^2+\lambda_1)
 -6\omega k_w(7\nu^2+4\ell)+72\omega(k_P\nu+2a_1a_2\omega)=0 \,.
\end{equation}
For $\omega\ne0$, the upper-left $2\times2$ block of the matrix in Eq.~\eqref{sm:fj-rem} has determinant $2\omega^2$. Each root of $H(\lambda_1,\nu)=0$ therefore uniquely determines $(\alpha,\beta)$ and hence at most one regular polarization branch. For $\omega=0$, Eq.~\eqref{sm:fj-rem} requires $\nu^2+4\ell=0$ for finite polarization parameters.

\emph{Local equivalence.---}Assume $\gamma=0$, $\omega\ne0$ and $a_1>a_2>0$. Suppress the Fourier phase and set $x=-x_2=\ii r$ and $Y=-X_0(x_1)/x_1^2$. In the ingoing principal frame, $N_x=\ii L$ and $N_{x_1}=(x-x_1)E_+/\sqrt{Y/2}$. Equation~\eqref{sm:null-factor} then gives
\begin{equation}\label{sm:fj-A}
 \frac{2\Omega_{++}}{Y}=R(r)\mathcal T_{x_1}\Psi_1 \,,\qquad
 2R(r)=\left.\mathcal T_x[\Psi_2(-x)]\right|_{x=\ii r} \,.
\end{equation}
At each radius, $\Omega$ satisfies Eq.~\eqref{sm:fj-odd}. For $\omega\ne0$, the joint angular solution space is two-dimensional for every root of Eq.~\eqref{sm:fj-lambda}, including repeated roots~\cite{Zhao:2026kcs}. Since $\mathcal B=\omega^2\ne0$ by Eq.~\eqref{sm:null-B}, both transforms in Eq.~\eqref{sm:fj-A} are injective. At a radius where $R\ne0$, two independent latitude solutions therefore yield a basis of joint angular solutions with linearly independent $++$ components. Thus the $++$ component uniquely determines the full angular solution, and Eq.~\eqref{sm:fj-A} implies $\Omega_{ij}=R(r)A_{ij}(x_1)$. The factorization extends through zeros of $R$ by continuity.

The Carter interchange replaces $a_1^2+a_2^2$ by $a_1^2+a_2^2-\mu$ at fixed $a_1a_2,k_P,k_w,\omega,\lambda_1,\nu$. It sends $X_0(x)$ to $X_0(x)+\mu x^2=X_2(x)$ while leaving $K(x)$ and $P(x^2)=\lambda_1x^2+k_w^2+2a_1a_2\nu$ unchanged. Equation~\eqref{sm:fj-rem} therefore gives the same $\alpha,\beta$. Continuing to $x=\ii r$ yields the radial equation for $R$, and injectivity again gives both local solutions.

In our conventions, these results reproduce the quintic spectral relation and the local angular and radial equations derived in~\cite{Zhao:2026kcs}. At fixed $(\omega,m_i,\lambda_1)$, distinct regular branches have distinct $\nu$. Their curvatures belong to independent eigenspaces of $F$, proving linear independence modulo gauge.

For MP--AdS, multiplying the determinant in Eq.~\eqref{sm:fj-rem} by $36$ reproduces the neutral gravitational quintic in Eq.~(S45) of Zhou~\cite{Zhou:2026cqs} under the identification $(h,u,R,J,U_1,L)=(\gamma,\Xi_*,-\ii\Omega_*,\ii k_w,\ii c_*,\nu)$.

\subsection{One spin in arbitrary dimensions}\label{sm:single}

Consider an asymptotically flat MP black hole with $a=a_1>0$ and $a_i=0$ for $i>1$. We take $\omega\ne0$ and restrict to perturbations invariant under rotations of the transverse $S^q$, where $q=D-4$. For $q=1$ we also impose reflection symmetry. The scalar potential has $m_i=0$ for $i>1$ and a constant transverse harmonic. Equation~\eqref{eq:sm4-inner} then requires $\widehat P_0=0$ on every shrinking interval. The matching conditions of Sec.~\ref{sm:spins}, including Eq.~\eqref{eq:sm4-zero} in odd dimensions, give $P(x^2)=\lambda_1x^{q+\delta}$.

\emph{Polarization conditions.---}With $d=a\omega-m_1$, we have $K(x)=x^{q+\delta}(\omega x^2-ad)$ and $X_0(x)=x^{q+\delta}(x^2-a^2)$. To express the polarization conditions in terms of the angular eigenvalues, introduce the combinations
\begin{equation}\label{sm:S-bridge}
 \lambda_{\rm S}=\lambda_1+d^2+2(q+2) \,,\qquad \nu_{\rm S}=(q+3)\omega\alpha-\lambda_1-2(q+1) \,.
\end{equation}
For $\alpha\beta\ne0$, we can cancel $x^{q+\delta}$ in $F(x)$ modulo $v(x)$. Reducing the remaining powers by $x^2\equiv\alpha x-\beta$ and setting the linear and constant coefficients to zero in turn gives
\begin{equation}\label{sm:santos-spectrum}
 2q(\omega\beta+ad)=\alpha\nu_{\rm S} \,,\qquad
 (q-1)(qa^2+\alpha^2\nu_{\rm S}/4) =\beta[(q+1)(q+\nu_{\rm S})-2q\omega\alpha] \,.
\end{equation}
Eliminating $\lambda_1,\alpha$ with Eq.~\eqref{sm:S-bridge} and $\beta$ with the first relation in Eq.~\eqref{sm:santos-spectrum}, we obtain a cubic in $\nu_{\rm S}$. Multiplying the second relation by $4(q+3)\omega^2$ gives precisely $F_{\rm S}(\lambda_{\rm S},\nu_{\rm S})=0$ in Eq.~(S6) of Santos~\cite{Santos:2026pbu}, who denotes $q$ by $n$.

For $q=1$, the second relation in Eq.~\eqref{sm:santos-spectrum} reduces to $\beta(1+\nu_{\rm S}-\omega\alpha)=0$. Since $\beta\ne0$, Eq.~\eqref{sm:S-bridge} gives $3\nu_{\rm S}=\lambda_1$. Thus regular reconstruction selects a single branch of the cubic in five dimensions.

\emph{Curvature components.---}The surviving latitude is $x_1=a\cos\theta$ and the radius of $S^q$ is $r\cos\theta$. Set $z=\omega x_u$ for $u=1,n$, so that $z=-\ii\omega r$ for the outgoing radial direction. Write $\widehat\alpha=\omega\alpha$, $\widehat\beta=\omega^2\beta$, $\eta=\nu_{\rm S}/q$ and $v_*(z)=z^2-\widehat\alpha z+\widehat\beta$. With $\mu=r_0^{q+1}$, define
\begin{equation*}
 T_*=(a\omega)^2-z^2-\delta_{un}\omega^2\mu(\ii x_u)^{1-q} \,,\qquad \chi_*=v_*(z)v_*(-z) \,.
\end{equation*}
For $\Psi=\Psi_u(z/\omega)$, Eq.~\eqref{sm:loc-ode} with $R_u=0$ becomes
\begin{equation}\label{sm:santos-scalar}
 \Psi''=\left(\frac{\chi_*'}{\chi_*}-\frac{T_*'}{T_*}-\frac qz\right)\Psi'
 +\left[\frac{(a\omega d-z^2)^2}{T_*^2}+\frac{\lambda_1}{T_*}
 -\frac{4(z^2+\widehat\beta)}{\chi_*}
 +\frac{2\widehat\alpha(a\omega d-z^2)(z^2-\widehat\beta)}{T_*\chi_*}\right]\Psi \,,
\end{equation}
where primes denote derivatives with respect to $z$. 

To reconstruct the curvature components, we apply the same change of variable to Eq.~\eqref{sm:null-ops}. Since $v(x_u)=\omega^{-2}v_*(z)$ and $D_{x_u}=\omega[\partial_z+(a\omega d-z^2)/T_*]$, we define the rescaled operator $\widehat{\mathcal T}_z=\omega^{-4}\mathcal T_{x_u}$. Suppressing the Fourier phase, we write $(\Psi_0,\bar\Psi_0,\Phi_{00})^{\mathsf T}=-\omega^6 f_{\rm S}\boldsymbol Y/4$. The radial factor is $f_{\rm S}=\widehat{\mathcal T}_z\Psi_n$ at $z=-\ii\omega r$, and the angular amplitudes at $z=\omega x_1$ are
\begin{equation}\label{sm:santos-angular}
 \boldsymbol Y=\begin{pmatrix}
 T_*\widehat{\mathcal T}_{-z}\Psi_1\\
 T_*\widehat{\mathcal T}_{z}\Psi_1\\
 \dfrac{q}{\chi_*}\left[\big((\eta-\widehat\alpha+2)z^2-2(a\omega)^2-\widehat\alpha a\omega d+\widehat\beta\eta\big)\Psi_1
 +\dfrac{z^2-\widehat\beta}{z}T_*\Psi_1'\right]
 \end{pmatrix} \,.
\end{equation}
The bar denotes the opposite angular leg at the same Fourier labels. In $\widehat{\mathcal T}_{-z}$ we use $\partial_{-z}=-\partial_z$. For the first two components, set $x=x_n$ and insert $l=-\ii N_x$ and $\pm\sqrt{a^2-x_1^2}\,N_{\mp x_1}/[\sqrt2\,\ii(x\pm x_1)]$ into Eq.~\eqref{sm:null-factor}. The factors $(x\pm x_1)^2$ cancel.

The third component is $\Phi_{00}=\delta R^{(4)}_{ll}/2$ on the four-dimensional base. Let $\mathsf X=N_x$ and take $\mathsf V$ to be $-\ii a$ times a Killing field on the transverse unit sphere whose orbit through the chosen point is a unit-speed geodesic. Then $g(\mathsf V,\mathsf V)=x^2x_1^2$ and the vacuum equation gives $\Phi_{00}=q\,\delta R_{XVXV}/(2x^2x_1^2)$. With $\Gamma=\tfrac12\nabla(x^2x_1^2)$, we have $\nabla_{\mathsf V}\mathsf V=-\Gamma$, $J\mathsf V=0$ and $U_V=0$. Hence Eq.~\eqref{sm:loc-ad} gives $\alpha h_{VV}=U(\Gamma)$. Varying $R_{XVXV}=-xx_1\nabla^2(xx_1)(\mathsf X,\mathsf X)$ with $\delta\mathsf X=-h^\sharp\mathsf X/2$ gives
\begin{equation*}
 \begin{split}
 \delta R_{XVXV} &=-\frac{x}{2}D_x^2\left(\frac{h_{VV}}{x}\right) +D_x h(\mathsf X,\Gamma)-h([\mathsf X,\Gamma],\mathsf X)-\tfrac12\Gamma h_{XX} \\
 &\quad+\mu(\ii x)^{1-q}x_1^2\left(\frac{q-1}{2\Delta_*}+\frac{x^2}{\Delta_*^2}\right)h_{XX} \,,
 \qquad \Delta_*=x^2-x_1^2 \,.
 \end{split}
\end{equation*}
Here $\Delta_*\Gamma=-xx_1^2[x^2-a^2+\mu(\ii x)^{1-q}]\partial_x+x^2x_1(x_1^2-a^2)\partial_{x_1}$. Substituting $U_X=(2-v'D_x)Z/v$, $D_xU_X=(\alpha-2x)h_{XX}$, $h_{XX}=\mathcal T_x Z$ and the mixed components from Eq.~\eqref{sm:loc-ad} cancels all terms involving $U(N_{-x})$. Using $2(\widehat\beta+a\omega d)=\widehat\alpha\eta$ from Eq.~\eqref{sm:santos-spectrum} then gives $\Phi_{00}=-\omega^6 f_{\rm S}Y_3/4$.

\emph{Angular and radial equations.---}We now verify that $\boldsymbol Y$ and $f_{\rm S}$ satisfy the curvature equations of Santos~\cite{Santos:2026pbu}. In the angular operators $K_C$ and $K_3$ of Eqs.~(S4)--(S5) therein, use $\Delta_q=T_*\partial_z^2+[q(a\omega)^2/z-(q+2)z]\partial_z$ and $\mathcal L_j^{(\pm)}=-\sqrt{T_*}\partial_z+[\pm(z^2-a\omega d)+jz]/\sqrt{T_*}$, with $\sqrt{T_*}=a\omega\sin\theta$. For each transformed component $\psi$, repeated differentiation and elimination of $\Psi''$ using Eq.~\eqref{sm:santos-scalar} give $\psi^{(j)}=\mathsf M_j(\Psi,\Psi')^{\mathsf T}$.

Write the radial equation (S31) of the same reference as $f_{\rm S}''=c_0f_{\rm S}+c_1f_{\rm S}'$ in $z$. With $\Pi_{\rm S}$ defined in Eq.~(S27d) therein, the rows for $f_{\rm S}$ satisfy
\begin{equation}\label{sm:santos-radial}
 c_1=\frac{\Pi_{\rm S}'}{\Pi_{\rm S}}-3\frac{T_*'}{T_*}-\frac qz \,,\qquad
 \det\begin{pmatrix}\mathsf M_0\\ \mathsf M_1\end{pmatrix} =\frac{2(q+2)\Pi_{\rm S}}{qT_*^2\chi_*} \,,\qquad
 \mathsf M_2=c_0\mathsf M_0+c_1\mathsf M_1 \,.
\end{equation}
For the radial derivatives use $z\partial_z r^{1-q}=(1-q)r^{1-q}$. In both calculations, write $(a\omega)^2d^2=(a\omega d)^2$ and substitute $\lambda_1=(q+3)\widehat\alpha-q\eta-2q-2$ and $a\omega d=\widehat\alpha\eta/2-\widehat\beta$. After clearing denominators, reduction modulo the second relation in Eq.~\eqref{sm:santos-spectrum} gives zero for all six components of $K_C\boldsymbol Y-\lambda_{\rm S}\boldsymbol Y$ and $K_3\boldsymbol Y-\nu_{\rm S}\boldsymbol Y$, as well as for the radial and determinant identities. This calculation involves no division by $q-1$ or differences of roots. The expression for $c_1$ also follows by logarithmic differentiation of the Wronskian, which is multiplied by the determinant in Eq.~\eqref{sm:santos-radial}.

Since $\Pi_{\rm S}\sim q^2z^2/2$ at infinity, the determinant is not identically zero. The radial map therefore spans both local solutions. For $Y_2$ the determinant is $T_*^2$ times the same expression at $\mu=0$, so the angular map is also injective.

Conversely, eliminate $\Delta_qY_3$ from the first two $K_3$ equations using the third $K_C$ equation. The coefficient matrix for $Y_1,Y_2$ has determinant $\nu_{\rm S}^2-qT_*\nu_{\rm S}/z^2-q^2(a\omega d+z^2)^2/z^2\sim-q^2z^2$ at infinity. Thus at a generic interior point $Y_3,Y_3'$ determine $Y_1,Y_2$ and, by differentiation and elimination of $Y_3''$, also $Y_1',Y_2'$. Uniqueness for the $K_C$ equations bounds the joint angular solution space by two dimensions. This proves local equivalence on every regular reconstruction branch, including $q=1$ and repeated roots, and establishes Eq.~(17).
